\documentclass[aps,prl,twocolumn,10pt,superscriptaddress,longbibliography,nofootinbib,floatfix]{revtex4-2}

\usepackage{amsmath,amssymb,amsfonts,amsthm,bm}
\usepackage{mathtools}
\usepackage{graphicx}
\usepackage{bbm}
\usepackage{hyperref}
\hypersetup{hidelinks}

\newcommand{\Tr}{\mathrm{Tr}}
\newcommand{\Var}{\mathrm{Var}}

\newcommand{\Ee}{\mathbb E}
\newcommand{\CC}{\mathbb C}
\newcommand{\RR}{\mathbb R}
\newcommand{\id}{\mathbbm{1}}
\newcommand{\ket}[1]{|#1\rangle}
\newcommand{\bra}[1]{\langle #1|}
\newcommand{\ip}[2]{\langle #1|#2\rangle}
\newcommand{\me}[3]{\langle #1|#2|#3\rangle}
\newcommand{\Fcl}{F_{\mathrm{cl}}}
\newcommand{\Fglob}{F^{\mathrm{glob}}}
\renewcommand{\Im}{\operatorname{Im}}
\renewcommand{\Re}{\operatorname{Re}}
\DeclareMathOperator{\osc}{osc}
\newcommand{\rih}[1]{\textit{#1}.---}

\theoremstyle{definition}
\newtheorem{algorithm}{Algorithm}

\begin{document}

\title{Lossless Sequential Readout of Quantum Sensors}

\author{Francis J. Headley}
\affiliation{Institut für Theoretische Physik, Eberhard-Karls-Universität Tübingen, 72076 Tübingen, Germany}
\email{francis.headley@gmail.com}
\noaffiliation
\author{Albert Cabot}
\affiliation{Institute for Cross-Disciplinary Physics and Complex Systems (IFISC) UIB-CSIC,
Campus Universitat Illes Balears, 07122 Palma de Mallorca, Spain}

\date{December 23, 2026}

\begin{abstract}
Measuring ancillas sequentially after they interact with a quantum sensor can lose information about the parameter, even with an optimal final sensor measurement. For a pure joint sensor-ancilla state, this loss equals four times the variance of the conditional Berry connection across measurement records. Extracting all the information about the parameter at time $T$ requires measurement bases that keep this connection constant. For feedback-free interactions, backward propagation from $T$ pre-computes sensor operators, the compensators, which allow us to determine each lossless measurement basis without constructing unmeasured ancillas. For time-homogeneous mixing channels, a single stationary compensator uniformly bounds the loss and attains the asymptotic information rate without fixing $T$. Together, our results give two computationally efficient adaptive protocols that, at a reference parameter value, saturate the ultimate sensitivity bound, the global quantum Fisher information, either at a fixed time or in its asymptotic growth rate. We demonstrate both protocols on a detuned driven qubit and evaluate an optical displacement approximation.
\end{abstract}

\maketitle

A quantum sensor can be probed sequentially by measuring ancillas after they interact with it, as in the case of a qubit interrogated by auxiliary qubits or an emitter which is monitored through its radiation field. Combining such a measurement record with a final measurement on the conditional sensor state yields, at most, the global quantum Fisher information (QFI) of the joint sensor--ancilla state~\cite{gammelmark_fisher_2014,genoni_cramerrao_2017,albarelli_restoring_2018,albarelli_ultimate_2017}. Such joint states can be a powerful metrological resource: near dissipative critical points~\cite{ilias_criticality_2022} or first-order dynamical phase transitions~\cite{macieszczak_dynamical_2016}, and in dissipative time crystals~\cite{cabot_continuous_2024,oconnor_attaining_2025}, the global QFI acquires enhanced scaling with probing time or system size, without initially entangled probes. Yet, simply measuring the ancillas in a fixed or generic basis typically falls short of this global bound: outcome probabilities depend only on amplitude magnitudes, so parameter information encoded in the relative phases between outcome branches is lost~\cite{durkin_preferred_2010,hofmann_uncertainty_2011}.

For a prepared multipartite pure state, the global QFI can be attained by measuring the subsystems one by one and adapting each basis to earlier outcomes~\cite{matsumoto_new_2002,zhou_saturating_2020}. In continuously monitored optical systems, fixed photon counting or homodyne detection is already optimal for certain Markovian models~\cite{gammelmark_fisher_2014,kiilerich_homodyne_2016,albarelli_restoring_2018,mattes_saturation_2025,oconnor_attaining_2025,lee_timescales_2025,belliardo_extracting_2026,mattes_intermittency_2026}. More generally, coherent-absorber and decoder schemes~\cite{girotti_estimating_2025,yang_efficient_2023} and twin-field sensors~\cite{li_achieving_2026} attain the asymptotic information rate, and an adaptive measurement filter achieves finite-time saturation when the system and absorber are in a joint pure stationary state~\cite{godley_guta_2023}.

In general finite-time sequential readout, however, each ancilla must be measured before later interactions take place, even though the saturation condition refers to the joint state at the final time $T$. Here we show that the information lost in the readout equals four times the variance of the conditional Berry connection across records, such that keeping this final-time connection unchanged at every step retains the global QFI in the record and final conditional state. Achieving this requires no auxiliary quantum system, but instead an adaptive choice of measurement basis for each ancilla. When the form of the interactions is known in advance and independent of prior outcomes, we enforce this condition causally by propagating the remaining evolution backward from $T$ into precomputed system operators. Combined with the current conditional state and its parameter derivative, these operators determine each lossless basis at a reference parameter value $\lambda_0$ without constructing the state of unmeasured ancillas.
For time-homogeneous mixing channels, a single stationary operator removes the need to fix the final time, keeping the loss uniformly bounded and attaining the optimal asymptotic QFI rate. We illustrate both protocols on a detuned driven qubit: at a representative detuning, where photon counting recovers only about $59\%$ of the global QFI, our readout saturates the bound at finite time, while the stationary protocol stays within about $0.1\%$ of it at long times. We also discuss an optical implementation via displaced photon counting.

\rih{QFI decomposition}We model sequential probing as a system $S$ (the sensor, together with any accessible memory measured at the end) interacting with ancillas $E_1,\ldots,E_N$, each initialized in a fixed pure state. We call these ancillas bins and refer to them collectively as the environment; in the optical setting they represent successive time bins of the emitted field~\cite{ciccarello_collision_2022,yang_efficient_2023}. At step $k$, a $\lambda$-dependent unitary $U_k$ couples $S$ to bin $E_k$, which does not interact with $S$ again, producing the joint pure state $\ket{\Psi_\lambda^{(N)}}=U_N\cdots U_1\ket{\Psi^{(0)}}$ from a product initial state $\ket{\Psi^{(0)}}$. The bins are measured in order, with each basis allowed to depend on prior outcomes; while the decomposition below holds for any pure joint state, this sequential structure enables efficient basis computation.

After $k$ measurements, the outcomes form a measurement record $r_k=(j_1,\ldots,j_k)$ (with $r_0=\varnothing$) and product bin vector $\ket{r_k}$, occurring with probability $p_{r_k}=\|(\bra{r_k}\otimes\id)\ket{\Psi_\lambda^{(N)}}\|^2$ and leaving $S$ and the unmeasured bins $E_{k+1},\ldots,E_N$ in $\ket{\psi_{r_k}^{(N)}}=(\bra{r_k}\otimes\id)\ket{\Psi_\lambda^{(N)}}/\sqrt{p_{r_k}}$. Because $U_{k+1},\ldots,U_N$ act trivially on $E_1,\ldots,E_k$, measuring each bin immediately after its interaction yields the same statistics and final-time conditional states, $\ket{\psi_{r_k}^{(N)}}$, as measuring them in $\ket{\Psi_\lambda^{(N)}}$.

All bases are fixed at a reference value $\lambda_0$, where all $\lambda$-derivatives are taken with the record and bases held fixed. Each conditional state inherits its phase from projecting $\ket{\Psi_\lambda^{(N)}}$ onto those vectors (a common $\lambda$-dependent global phase shifts all connections equally and leaves their variance unchanged). Throughout, we assume smooth record probabilities and locally constant support near $\lambda_0$ (i.e., the set of nonzero-probability records is unchanged in a neighborhood of $\lambda_0$).

We define the conditional Berry connection~\cite{berry_quantal_1984}
\begin{equation}
\beta_{r_k}^{(N)}=\Im\ip{\psi_{r_k}^{(N)}}{\partial_\lambda\psi_{r_k}^{(N)}}.
\label{eq:connection}
\end{equation}
For a normalized state, $\ip{\psi_{r_k}^{(N)}}{\partial_\lambda\psi_{r_k}^{(N)}}$ is purely imaginary and gives the component of $\ket{\partial_\lambda\psi_{r_k}^{(N)}}$ parallel to the state. Writing $\Fcl(k)=\Ee_{r_k}[(\partial_\lambda\ln p_{r_k})^2]$ for the record's classical Fisher information (CFI)~\cite{oconnor_fisher_2024} (with $\Ee_{r_k}[f]=\sum_{r_k}p_{r_k}f_{r_k}$) and $F(\psi)=4(\ip{\partial_\lambda\psi}{\partial_\lambda\psi}-|\ip\psi{\partial_\lambda\psi}|^2)$ for the pure-state QFI~\cite{braunstein_statistical_1994}, the global QFI satisfies the decomposition (Appendix~\ref{app:budget})
\begin{equation}
\Fglob_N=\Fcl(k)+\Ee_{r_k}\big[F(\psi_{r_k}^{(N)})\big]+4\Var_{r_k}(\beta_{r_k}^{(N)}).
\label{eq:budget}
\end{equation}

\begin{figure}[!t]
\centering
\includegraphics[width=\columnwidth]{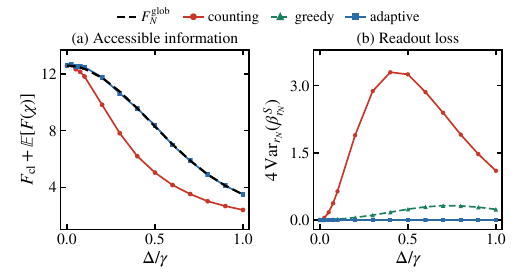}
\caption{Information recovered and lost at $T=5/\gamma$ ($\gamma=\Omega=1$, $\delta t=0.01$, $4\times10^4$ records per point, units of $\gamma^{-2}$). (a)~Sampled $\Fcl(N)+\Ee_{r_N}[F(\chi_{r_N})]$ for counting and adaptive readout versus the independently calculated $\Fglob_N$ (dashed). (b)~Sampled counting and greedy losses; the ideal adaptive loss vanishes by Eq.~\eqref{eq:saturation}.}
\label{fig:qfi}
\end{figure}
The first two terms are simply the QFI retained in the record and final-time conditional state~\cite{combes_limits_2014}, whereas the variance term quantifies the information which is lost when the measurement erases coherence between outcome branches.

Once all $N$ bins have been measured and no unmeasured ancillas remain, the conditional state reduces to the system state $\ket{\chi_{r_N}}=\ket{\psi_{r_N}^{(N)}}$, with system connection $\beta^S_{r_N}=\Im\ip{\chi_{r_N}}{\partial_\lambda\chi_{r_N}}=\beta_{r_N}^{(N)}$, such that Eq.~\eqref{eq:budget} gives
\begin{equation}
\Fcl(N)+\Ee_{r_N}\big[F(\chi_{r_N})\big]\le\Fglob_N,
\label{eq:sandwich}
\end{equation}
with a deficit of $4\Var_{r_N}(\beta^S_{r_N})$. Since the connection starts at a single initial value and each measurement adds a nonnegative increment to its variance (Appendix~\ref{app:construction}), this deficit vanishes if and only if every nonzero-probability outcome preserves said connection. To enforce this in real time, we must evaluate $\beta_{r_k}^{(N)}$ during the experiment, while also accounting for interactions that have not yet occurred.

\begin{figure}[!t]
\centering
\includegraphics[width=\columnwidth]{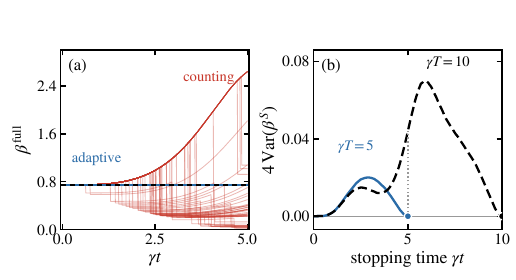}
\caption{Connection preservation and early stopping ($\Delta=0.4\gamma$, $\gamma=\Omega=1$, $\delta t=0.01$; units of $\gamma^{-1}$ and $\gamma^{-2}$). (a)~Full connection $\beta_{r_k}^{(N)}$ ($\beta^{\mathrm{full}}$) for $55$ records at $\gamma T=5$: photon counting (red) spreads across records, while adaptive readout (blue) remains fixed at its initial value (black dashed). (b)~Early-stopping loss $4\Var_{r_k}(\beta^S_{r_k})$ ($6\times10^4$ records each) for readouts optimized for $\gamma T=5$ (blue solid) and $\gamma T=10$ (black dashed); each vanishes at its own target time (dotted line at $\gamma t_k=5$).}
\label{fig:traj}
\end{figure}

\rih{Backward compensator}Let $\ket{\tilde\chi_{r_k}}$ and $\ket{\chi_{r_k}}=\ket{\tilde\chi_{r_k}}/\sqrt{p_{r_k}}$ be the unnormalized and normalized system states immediately after measurement $k$, with tildes denoting unnormalized states. When the interactions do not depend on prior outcomes, the remaining evolution $V_k$ prepares the unmeasured bins $E_{k+1},\ldots,E_N$ and applies $U_{k+1},\ldots,U_N$. This isometry maps the current system state to the final-time conditional state,
\begin{equation}
\ket{\tilde\psi_{r_k}^{(N)}}=V_k\ket{\tilde\chi_{r_k}}.
\label{eq:truebranch}
\end{equation}
Differentiating Eq.~\eqref{eq:truebranch} separates the parameter dependence of the current state from that of the remaining evolution. The latter enters the connection through the system operator
\begin{equation}
G_k:=V_k^\dagger(\partial_\lambda V_k),\qquad G_N=0,
\label{eq:Gdef}
\end{equation}
which we call the compensator (leaving its dependence on $N$ implicit). With the current system connection $\beta^S_{r_k}=\Im\ip{\chi_{r_k}}{\partial_\lambda\chi_{r_k}}$, the full connection decomposes as
\begin{equation}
\beta_{r_k}^{(N)}=\beta^S_{r_k}+\Im\me{\chi_{r_k}}{G_k}{\chi_{r_k}},
\label{eq:connectiondecomposition}
\end{equation}
which reduces to $\beta^S_{r_N}$ at the final step $k=N$, where no interactions remain and $G_N=0$.

In terms of the Kraus operators $K_\alpha^{(k+1)}$ for interaction $k+1$ in a fixed, parameter-independent bin basis, $G_k$ obeys the backward recursion
\begin{equation}
\begin{aligned}
G_k={}&\sum_\alpha K_\alpha^{(k+1)\dagger}G_{k+1}K_\alpha^{(k+1)}\\
&+\sum_\alpha K_\alpha^{(k+1)\dagger}\partial_\lambda K_\alpha^{(k+1)},\qquad G_N=0.
\end{aligned}
\label{eq:compensator}
\end{equation}
The first sum propagates the parameter dependence of later steps backward through interaction $k+1$, while the second adds the contribution of interaction $k+1$ itself. Because the future interactions are known in advance and independent of measurement outcomes, the operators $G_k$ are independent of the record and can be precomputed before the experiment. All record dependence in Eq.~\eqref{eq:connectiondecomposition} enters through the past-conditioned state $\ket{\chi_{r_k}}$, so this backward propagation is fully causal.

\rih{Lossless measurement basis}To construct a lossless measurement at bin $k+1$, we need the probability and full connection for each candidate outcome. Both follow from two operators on the next bin $E_{k+1}$:
$R_{r_k}:=\Tr_{\mathrm{rest}}\ket{\psi_{r_k}^{(N)}}\bra{\psi_{r_k}^{(N)}}$ and
$C_{r_k}:=\Tr_{\mathrm{rest}}\ket{\partial_\lambda\psi_{r_k}^{(N)}}\bra{\psi_{r_k}^{(N)}}$,
where ``rest'' denotes $S$ together with bins $E_{k+2},\ldots,E_N$. Although the reduced state $R_{r_k}$ determines the outcome probabilities, the connection is encoded in the Hermitian operator $W_{r_k}=(C_{r_k}-C_{r_k}^\dagger)/(2i)$ and
\begin{equation}
\begin{aligned}
X_{r_k}&:=W_{r_k}-\beta_{r_k}^{(N)}R_{r_k},\\
\beta_{r_k}^{(N)}&=\Tr W_{r_k},\qquad \Tr R_{r_k}=1.
\end{aligned}
\label{eq:Xdef}
\end{equation}
An outcome $j$ with bin vector $\ket{u_{j\mid r_k}}$ extends the record to $r_{k+1}=(r_k,j)$ with a conditional probability $p(j\mid r_k):=p_{r_{k+1}}/p_{r_k}=\me{u_{j\mid r_k}}{R_{r_k}}{u_{j\mid r_k}}$. Its diagonal element in $W_{r_k}$ is $p(j\mid r_k)\beta_{r_{k+1}}^{(N)}$, so
\begin{equation}
\me{u_{j\mid r_k}}{X_{r_k}}{u_{j\mid r_k}}
=p(j\mid r_k)\big(\beta_{r_{k+1}}^{(N)}-\beta_{r_k}^{(N)}\big).
\end{equation}
Any basis in which all diagonal elements of $X_{r_k}$ vanish therefore preserves the full connection across every nonzero-probability outcome. Conversely, achieving zero final variance requires this condition on every nonzero-probability branch (Appendix~\ref{app:construction}).

As shown in Appendix~\ref{app:compensator}, $R_{r_k}$ and $C_{r_k}$ can be evaluated directly from $\ket{\tilde\chi_{r_k}}$, $\ket{\partial_\lambda\tilde\chi_{r_k}}$, the Kraus operators $K_\alpha^{(k+1)}$ and their derivatives, and the stored compensator $G_{k+1}$ (Algorithm~\ref{alg:readout}). Each adaptive basis is thus computed in system space, without constructing the state of the unmeasured bins.

Because $X_{r_k}$ is Hermitian and traceless, an orthonormal zero-diagonal basis always exists and can be constructed explicitly (Algorithm~\ref{alg} in Appendix~\ref{app:construction}). For a two-level bin, writing $X=\bm w\cdot\bm\sigma$ in terms of the bin Pauli matrices $\bm\sigma$, any measurement axis $\hat n$ orthogonal to $\bm w$ gives a zero-diagonal basis.

\begin{figure}[!t]
\centering
\includegraphics[width=\columnwidth]{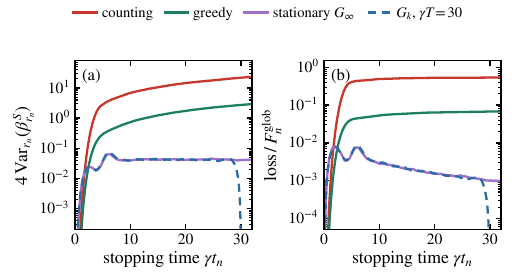}
\caption{Stationary versus finite-horizon readout at $\Delta=0.6\gamma$ ($\gamma=\Omega=1$, $\delta t=0.01$, $10^4$ records per curve). (a)~Early-stopping loss $4\Var_{r_n}(\beta^S_{r_n})$ and (b)~fractional loss of $\Fglob_n$ versus stopping time $\gamma t_n$. The stationary readout ($G_\infty$) closely tracks the finite-horizon readout ($\gamma T=30$) until the last few lifetimes, where the latter vanishes at $\gamma T=30$ (below the plotted range), whereas the photon-counting and greedy losses continue to grow.}
\label{fig:stationary}
\end{figure}

\rih{Saturation}Choosing a zero-diagonal basis at every step keeps $\beta_{r_k}^{(N)}$ equal to its initial value for every record. At $k=N$, this value coincides with the system connection $\beta^S_{r_N}$, whose variance therefore vanishes, so Eq.~\eqref{eq:sandwich} holds with equality:
\begin{equation}
\Fglob_N=\Fcl(N)+\Ee_{r_N}\big[F(\chi_{r_N})\big].
\label{eq:saturation}
\end{equation}
Combining the measurement record with a final system measurement in the eigenbasis of the conditional state's symmetric logarithmic derivative then attains $\Fglob_N$~\cite{braunstein_statistical_1994}. Saturation holds at $\lambda_0$ for any finite-dimensional pure joint state meeting the smoothness and constant-support conditions above; bases chosen for $\lambda_0$ need not remain optimal at other parameter values.

For a prepared pure joint state, the construction works in any measurement order and finite-dimensional partition, whereas sequential readout measures each bin after its last interaction. Neither stationary initialization nor Markovianity is required: non-Markovian memory can be absorbed into $S$ (cf.~Refs.~\cite{andre_parameter_2026,schumann_nonmarkovianity_2026}), provided it enters the backward recursion and final measurement, with computational cost set by the enlarged dimension of $S$.

\rih{Detuned driven qubit}To illustrate the protocol, we estimate the Rabi frequency $\lambda=\Omega$ of a driven qubit at fixed detuning $\Delta$, $H=\Delta|e\rangle\langle e|+\frac{\Omega}{2}\sigma_x$, initialized in $|g\rangle$, that decays at rate $\gamma$ into two-level bins (vacuum and one-photon states). In this bin basis, each step acts through the Kraus operators (Appendix~\ref{app:numerics})
\begin{equation}
K_0=e^{-iH\delta t}\,\mathrm{diag}\big(1,\sqrt{1-\gamma\delta t}\big),\quad K_1=\sqrt{\gamma\delta t}\,\sigma_-,
\label{eq:qubitmodel}
\end{equation}
in the sensor basis $(\ket g,\ket e)$, with time step $\delta t$, $t_k=k\delta t$, and $T=N\delta t$. The bins can be ancilla qubits probing the sensor sequentially, or time bins of the emitted field. As $\delta t\to0$, the averaged dynamics is a Lindblad equation with jump operator $\sqrt\gamma\,\sigma_-$, describing driven spontaneous emission~\cite{ciccarello_collision_2022, yang_efficient_2023}.

On resonance ($\Delta=0$), a fixed phase choice for $\ket e$ and the one-photon state makes all conditional amplitudes real under photon counting. Hence $\beta^S_{r_N}=0$, and Eq.~\eqref{eq:budget} shows that photon counting followed by an optimal final sensor measurement already saturates $\Fglob_N$ at finite $N$. While saturation in the zero detuning case can be achieved by photon counting, consistent with Refs.~\cite{gammelmark_fisher_2014,mattes_saturation_2025}, the presented formalism goes beyond the regime considered there, allowing saturation for all detunings. For a given non-zero detuning, the amplitudes can no longer be made real by a phase choice, and photon counting loses information.

\rih{Readout comparison}We compare three readout strategies: photon counting, which measures every bin in the fixed vacuum/one-photon basis; greedy adaptive readout, which sets $G_{k+1}=0$ and chooses each basis as if step $k + 1$ were the final step, ignoring all subsequent interactions; and the full adaptive readout, which retains $G_{k+1}$ to account for all remaining interactions up to the target time $T$.

Figure~\ref{fig:qfi}(a) compares the total information recovered from the record and a final sensor measurement at $T=5/\gamma$. At $\Delta=0.6\gamma$, photon counting recovers approximately $59\%$ of $\Fglob_N$, while the sampled adaptive values agree with $\Fglob_N$ within statistical uncertainty, as guaranteed by Eq.~\eqref{eq:saturation}. As shown in Fig.~\ref{fig:qfi}(b), greedy readout reduces the counting loss without eliminating it, whereas on resonance all three ideal readouts are lossless; representative values and uncertainties are listed in Table~\ref{tab:results}.

\rih{Early stopping}A readout optimized for final step $N$ need not be lossless if the experiment stops early at $k<N$. Ending at an earlier time $t_k<T$ omits later interactions and leaves the final measurement acting on the sensor at $t_k$, such that the relevant QFI decomposition is that of the joint state evolved to step $k$:
\begin{equation}
\Fglob_k=\Fcl(k)+\Ee_{r_k}[F(\chi_{r_k})]+4\Var_{r_k}(\beta^S_{r_k}).
\label{eq:stoppingbudget}
\end{equation}
As the ideal horizon-$N$ readout keeps $\beta_{r_k}^{(N)}$ constant across records [Fig.~\ref{fig:traj}(a)], Eq.~\eqref{eq:connectiondecomposition} forces the record-to-record fluctuations in $\beta^S_{r_k}$ to cancel with those in $\Im\me{\chi_{r_k}}{G_k}{\chi_{r_k}}$, leaving both with nonzero, equal variances for $k<N$ until $G_N=0$ at the final step. Figure~\ref{fig:traj}(b) compares readouts optimized for $\gamma T=5$ and $\gamma T=10$: at $\gamma t_k=5$, the former is lossless while the latter still shows a finite loss, and the loss is nonmonotonic in $t_k$ as each point corresponds to a distinct experiment stopped at $t_k$.

Separating the record CFI from the conditional sensor QFI across stopping times (Fig.~\ref{fig:budgettime} in Appendix~\ref{app:numerics}) shows the record carrying an increasing share of $\Fglob_k$: for the driven qubit, $\Fglob_k$ grows linearly in $k$~\cite{gammelmark_fisher_2014,godley_guta_2023} while $\mathbb{E}_{r_k}[F(\chi_{r_k})]$ saturates, so at longer times the sensor measurement can be omitted at a smaller relative cost.

\rih{Stationary readout}Because Eq.~\eqref{eq:compensator} runs backward from $G_N=0$, every finite-horizon basis depends on the final step $N$ selected before the experiment, and stopping early leaves a nonzero loss [Fig.~\ref{fig:traj}(b)]. When every step applies the same time-independent mixing channel $\mathcal E(\rho)=\sum_\alpha K_\alpha\rho K_\alpha^\dagger$, however, a single $N$-independent operator can keep the loss uniformly bounded at every stopping time.

Let $\mathcal E^\dagger(Y)=\sum_\alpha K_\alpha^\dagger YK_\alpha$ be the adjoint channel and $Q=\sum_\alpha K_\alpha^\dagger\partial_\lambda K_\alpha$ the anti-Hermitian single-step source, such that iterating Eq.~\eqref{eq:compensator} gives $G_k=\sum_{p=0}^{N-k-1}(\mathcal E^\dagger)^p(Q)$. Because $\mathcal E$ is mixing, it has a unique stationary state $\rho_{\mathrm{ss}}$ and $(\mathcal E^\dagger)^p(Q)\to c\id$ as $p\to\infty$, where $c=\Tr(\rho_{\mathrm{ss}}Q)$ is purely imaginary. Subtracting this steady-state limit defines the convergent stationary compensator $G_\infty=\sum_{p=0}^\infty[(\mathcal E^\dagger)^p(Q)-c\id]$, which is the unique anti-Hermitian solution of
\begin{equation}
G_\infty-\mathcal E^\dagger(G_\infty)=Q-c\id,\qquad \Tr(\rho_{\mathrm{ss}}G_\infty)=0.
\label{eq:Ginfdef}
\end{equation}
Writing the finite sum for $G_k$ as the full series minus its tail yields the exact decomposition (Appendix~\ref{app:stationary})
\begin{equation}
G_k=(N-k)c\id+G_\infty-(\mathcal E^\dagger)^{N-k}(G_\infty).
\label{eq:Gdecomp}
\end{equation}
The first term is an imaginary multiple of $\id$, which leaves $X_{r_k}$ and thus the zero-diagonal basis unchanged (Appendix~\ref{app:stationary}). The second term, $G_\infty$, is independent of $N$ and accounts for the state-dependent transient phase accumulated during relaxation. The remaining $N$ dependence sits in the third term, which decays exponentially as $N-k$ grows. Far from the end of the run, the finite-horizon readout therefore selects nearly the same basis as a stationary readout that substitutes $G_\infty$ for $G_{k+1}$ at every step [Eq.~\eqref{eq:slices3} in Appendix~\ref{app:compensator}].

For any stopping step $n$ chosen independently of the measurement record, we show in Appendix~\ref{app:stationary} that the stationary readout loss satisfies
\begin{equation}
\begin{aligned}
4\Var_{r_n}(\beta^S_{r_n})&=4\Var_{r_n}\!\big(\Im\me{\chi_{r_n}}{G_\infty}{\chi_{r_n}}\big)\\
&\le\osc(G_\infty)^2,
\end{aligned}
\label{eq:stationaryloss}
\end{equation}
where $\osc(G_\infty)$ is the difference between the largest and smallest eigenvalues of $-iG_\infty$. Because the stationary readout keeps $\beta^S_{r_n}+\Im\me{\chi_{r_n}}{G_\infty}{\chi_{r_n}}$ constant across records, the loss is given by the variance of the remaining transient phase at step $n$ and is bounded independently of $n$. Whenever $\Fglob_n=fn+O(1)$ with asymptotic rate $f>0$~\cite{godley_guta_2023}, the fractional loss therefore falls at least as $\osc(G_\infty)^2/\Fglob_n=O(1/n)$, attaining the optimal QFI rate $f$ without prescribing $n$ in advance. On the detuned qubit at $\Delta=0.6\gamma$ [Fig.~\ref{fig:stationary}], the stationary loss stays near $0.04\gamma^{-2}$ from $\gamma t_n\approx5$ to $30$ (about $0.1\%$ of $\Fglob_n$ at $\gamma t_n=30$), well below the analytical bound $\osc(G_\infty)^2\approx2.38\gamma^{-2}$, whereas the photon-counting and greedy losses continue to grow.

\rih{Optical implementation}To assess optical feasibility, we first quantify how far the adaptive basis deviates from photon counting. Writing $X=\bm w\cdot\bm\sigma$, we find that the diagonal elements of $X$ in the photon-counting basis are $(w_z,-w_z)$, so a nonzero $w_z$ shifts the connection differently for the two outcomes and causes readout loss. Whenever $X\ne0$, the nearest lossless axis is tilted from the counting axis by $\theta=\arcsin(|w_z|/\|\bm w\|)$. Across the detuning sweep, the tilt averaged over records and time remains below $2.3^\circ$, vanishing on resonance where $w_z=0$, although individual steps can require larger rotations.

With a two-dimensional collision bin, applying a coherent displacement $D(\zeta)$ before photon detection approximates a rotated basis (cf.~weak-local-oscillator and displaced-null schemes~\cite{wiseman_robust_2000,vivasviana_spectral_2025,girotti_displaced_2024,avagyan_homodyne_2026}), with $\zeta$ fixed by the target axis (Appendix~\ref{app:displacement}). Although binary click/no-click operators differ from the ideal projectors by $O(|\zeta|^4)$ for weak displacements, that difference does not bound the information loss, and merging all $n\ge1$ events generally leaves the conditional state mixed, outside the pure-state decomposition of Eq.~\eqref{eq:budget}. Photon-number resolution preserves purity and yields a total readout loss of about $1.3\times10^{-3}\gamma^{-2}$ at $\Delta=0.6\gamma$ (Appendix~\ref{app:displacement}).

\rih{Discussion} Saturating the global QFI with a causal sequential readout reduces to selecting adaptive measurement bases in system space. Propagating future interactions backward from the final time $T$ fixes, at each step, the basis that preserves all parameter information. For time-homogeneous mixing channels, decomposing the compensator isolates a single stationary operator $G_\infty$. This operator removes the need to fix $T$ in advance, keeps the readout loss uniformly bounded at every stopping step, and attains the asymptotic QFI rate.

Beyond this idealized pure-state setting, unmonitored decay or imperfect detection ($\eta<1$) makes the joint state mixed and requires a mixed-state attainability analysis, even when the noisy quantum Cram\'er--Rao bound can be evaluated~\cite{khan_tensor_2025,yang_noisy_2026}. Experimentally, qubit ancillas require only a single-qubit rotation before readout, whereas our weak-displacement optical approximation is restricted to two-dimensional collision bins; exact realizations for finite-duration optical modes or higher-dimensional bins remain open problems. Finally, because the bases are computed at a reference value $\lambda_0$, a full protocol must combine the ancilla readout with a preliminary estimate and the final conditional sensor measurement. In Appendix~\ref{app:numerics}, a $5\%$ reference error in $\Omega$ at $\Delta=0.4\gamma$ causes a readout loss of $6.7\times10^{-3}\gamma^{-2}$ for the ancilla readout alone, without modeling initial estimation or final-measurement errors.

\begin{acknowledgments}
We thank Robert Mattes and Francesco Albarelli for fruitful discussions as well as comments on the manuscript. FJH acknowledges the EU EIC Pathfinder project QuCoM (101046973). AC acknowledges support from both the Spanish Ministerio de Ciencia, Innovación y Universidades and Universitat de les Illes Balears through the Beatriz Galindo programme (BG24/00134).

The authors used AI-based tools (Claude Opus 5.5) to assist with code development and as a sounding board during the writing of this paper. All results were derived and checked by hand, and the authors take full responsibility for the content of this manuscript.
\end{acknowledgments}

\rih{Data availability}The numerical data and code supporting this study are available at \url{https://github.com/F-Heidemann/adaptive-qfi-readout}.

\bibliography{references}

\begin{thebibliography}{37}%
\makeatletter
\providecommand \@ifxundefined [1]{%
 \@ifx{#1\undefined}
}%
\providecommand \@ifnum [1]{%
 \ifnum #1\expandafter \@firstoftwo
 \else \expandafter \@secondoftwo
 \fi
}%
\providecommand \@ifx [1]{%
 \ifx #1\expandafter \@firstoftwo
 \else \expandafter \@secondoftwo
 \fi
}%
\providecommand \natexlab [1]{#1}%
\providecommand \enquote  [1]{``#1''}%
\providecommand \bibnamefont  [1]{#1}%
\providecommand \bibfnamefont [1]{#1}%
\providecommand \citenamefont [1]{#1}%
\providecommand \href@noop [0]{\@secondoftwo}%
\providecommand \href [0]{\begingroup \@sanitize@url \@href}%
\providecommand \@href[1]{\@@startlink{#1}\@@href}%
\providecommand \@@href[1]{\endgroup#1\@@endlink}%
\providecommand \@sanitize@url [0]{\catcode `\\12\catcode `\$12\catcode
  `\&12\catcode `\#12\catcode `\^12\catcode `\_12\catcode `\%12\relax}%
\providecommand \@@startlink[1]{}%
\providecommand \@@endlink[0]{}%
\providecommand \url  [0]{\begingroup\@sanitize@url \@url }%
\providecommand \@url [1]{\endgroup\@href {#1}{\urlprefix }}%
\providecommand \urlprefix  [0]{URL }%
\providecommand \Eprint [0]{\href }%
\providecommand \doibase [0]{https://doi.org/}%
\providecommand \selectlanguage [0]{\@gobble}%
\providecommand \bibinfo  [0]{\@secondoftwo}%
\providecommand \bibfield  [0]{\@secondoftwo}%
\providecommand \translation [1]{[#1]}%
\providecommand \BibitemOpen [0]{}%
\providecommand \bibitemStop [0]{}%
\providecommand \bibitemNoStop [0]{.\EOS\space}%
\providecommand \EOS [0]{\spacefactor3000\relax}%
\providecommand \BibitemShut  [1]{\csname bibitem#1\endcsname}%
\let\auto@bib@innerbib\@empty
\bibitem [{\citenamefont {Gammelmark}\ and\ \citenamefont
  {M{\o}lmer}(2014)}]{gammelmark_fisher_2014}%
  \BibitemOpen
  \bibfield  {author} {\bibinfo {author} {\bibfnamefont {S.}~\bibnamefont
  {Gammelmark}}\ and\ \bibinfo {author} {\bibfnamefont {K.}~\bibnamefont
  {M{\o}lmer}},\ }\bibfield  {title} {\bibinfo {title} {Fisher information and
  the quantum {Cram\'er-Rao} sensitivity limit of continuous measurements},\
  }\href {https://doi.org/10.1103/PhysRevLett.112.170401} {\bibfield  {journal}
  {\bibinfo  {journal} {Phys. Rev. Lett.}\ }\textbf {\bibinfo {volume} {112}},\
  \bibinfo {pages} {170401} (\bibinfo {year} {2014})},\ \Eprint
  {https://arxiv.org/abs/1310.5802} {arXiv:1310.5802} \BibitemShut {NoStop}%
\bibitem [{\citenamefont {Genoni}(2017)}]{genoni_cramerrao_2017}%
  \BibitemOpen
  \bibfield  {author} {\bibinfo {author} {\bibfnamefont {M.~G.}\ \bibnamefont
  {Genoni}},\ }\bibfield  {title} {\bibinfo {title} {{Cram\'er-Rao} bound for
  time-continuous measurements in linear {Gaussian} quantum systems},\ }\href
  {https://doi.org/10.1103/PhysRevA.95.012116} {\bibfield  {journal} {\bibinfo
  {journal} {Phys. Rev. A}\ }\textbf {\bibinfo {volume} {95}},\ \bibinfo
  {pages} {012116} (\bibinfo {year} {2017})},\ \Eprint
  {https://arxiv.org/abs/1608.08429} {arXiv:1608.08429} \BibitemShut {NoStop}%
\bibitem [{\citenamefont {Albarelli}\ \emph {et~al.}(2018)\citenamefont
  {Albarelli}, \citenamefont {Rossi}, \citenamefont {Tamascelli},\ and\
  \citenamefont {Genoni}}]{albarelli_restoring_2018}%
  \BibitemOpen
  \bibfield  {author} {\bibinfo {author} {\bibfnamefont {F.}~\bibnamefont
  {Albarelli}}, \bibinfo {author} {\bibfnamefont {M.~A.~C.}\ \bibnamefont
  {Rossi}}, \bibinfo {author} {\bibfnamefont {D.}~\bibnamefont {Tamascelli}},\
  and\ \bibinfo {author} {\bibfnamefont {M.~G.}\ \bibnamefont {Genoni}},\
  }\bibfield  {title} {\bibinfo {title} {Restoring {Heisenberg} scaling in
  noisy quantum metrology by monitoring the environment},\ }\href
  {https://doi.org/10.22331/q-2018-12-03-110} {\bibfield  {journal} {\bibinfo
  {journal} {Quantum}\ }\textbf {\bibinfo {volume} {2}},\ \bibinfo {pages}
  {110} (\bibinfo {year} {2018})},\ \Eprint {https://arxiv.org/abs/1803.05891}
  {arXiv:1803.05891} \BibitemShut {NoStop}%
\bibitem [{\citenamefont {Albarelli}\ \emph {et~al.}(2017)\citenamefont
  {Albarelli}, \citenamefont {Rossi}, \citenamefont {Paris},\ and\
  \citenamefont {Genoni}}]{albarelli_ultimate_2017}%
  \BibitemOpen
  \bibfield  {author} {\bibinfo {author} {\bibfnamefont {F.}~\bibnamefont
  {Albarelli}}, \bibinfo {author} {\bibfnamefont {M.~A.~C.}\ \bibnamefont
  {Rossi}}, \bibinfo {author} {\bibfnamefont {M.~G.~A.}\ \bibnamefont
  {Paris}},\ and\ \bibinfo {author} {\bibfnamefont {M.~G.}\ \bibnamefont
  {Genoni}},\ }\bibfield  {title} {\bibinfo {title} {Ultimate limits for
  quantum magnetometry via time-continuous measurements},\ }\href
  {https://doi.org/10.1088/1367-2630/aa9840} {\bibfield  {journal} {\bibinfo
  {journal} {New J. Phys.}\ }\textbf {\bibinfo {volume} {19}},\ \bibinfo
  {pages} {123011} (\bibinfo {year} {2017})},\ \Eprint
  {https://arxiv.org/abs/1706.00485} {arXiv:1706.00485} \BibitemShut {NoStop}%
\bibitem [{\citenamefont {Ilias}\ \emph {et~al.}(2022)\citenamefont {Ilias},
  \citenamefont {Yang}, \citenamefont {Huelga},\ and\ \citenamefont
  {Plenio}}]{ilias_criticality_2022}%
  \BibitemOpen
  \bibfield  {author} {\bibinfo {author} {\bibfnamefont {T.}~\bibnamefont
  {Ilias}}, \bibinfo {author} {\bibfnamefont {D.}~\bibnamefont {Yang}},
  \bibinfo {author} {\bibfnamefont {S.~F.}\ \bibnamefont {Huelga}},\ and\
  \bibinfo {author} {\bibfnamefont {M.~B.}\ \bibnamefont {Plenio}},\ }\bibfield
   {title} {\bibinfo {title} {Criticality-enhanced quantum sensing via
  continuous measurement},\ }\href
  {https://doi.org/10.1103/PRXQuantum.3.010354} {\bibfield  {journal} {\bibinfo
   {journal} {PRX Quantum}\ }\textbf {\bibinfo {volume} {3}},\ \bibinfo {pages}
  {010354} (\bibinfo {year} {2022})},\ \Eprint
  {https://arxiv.org/abs/2108.06349} {arXiv:2108.06349 [quant-ph]} \BibitemShut
  {NoStop}%
\bibitem [{\citenamefont {Macieszczak}\ \emph {et~al.}(2016)\citenamefont
  {Macieszczak}, \citenamefont {Gu{\c{t}}{\u{a}}}, \citenamefont {Lesanovsky},\
  and\ \citenamefont {Garrahan}}]{macieszczak_dynamical_2016}%
  \BibitemOpen
  \bibfield  {author} {\bibinfo {author} {\bibfnamefont {K.}~\bibnamefont
  {Macieszczak}}, \bibinfo {author} {\bibfnamefont {M.}~\bibnamefont
  {Gu{\c{t}}{\u{a}}}}, \bibinfo {author} {\bibfnamefont {I.}~\bibnamefont
  {Lesanovsky}},\ and\ \bibinfo {author} {\bibfnamefont {J.~P.}\ \bibnamefont
  {Garrahan}},\ }\bibfield  {title} {\bibinfo {title} {Dynamical phase
  transitions as a resource for quantum enhanced metrology},\ }\href
  {https://doi.org/10.1103/PhysRevA.93.022103} {\bibfield  {journal} {\bibinfo
  {journal} {Phys. Rev. A}\ }\textbf {\bibinfo {volume} {93}},\ \bibinfo
  {pages} {022103} (\bibinfo {year} {2016})},\ \Eprint
  {https://arxiv.org/abs/1411.3914} {arXiv:1411.3914 [quant-ph]} \BibitemShut
  {NoStop}%
\bibitem [{\citenamefont {Cabot}\ \emph {et~al.}(2024)\citenamefont {Cabot},
  \citenamefont {Carollo},\ and\ \citenamefont
  {Lesanovsky}}]{cabot_continuous_2024}%
  \BibitemOpen
  \bibfield  {author} {\bibinfo {author} {\bibfnamefont {A.}~\bibnamefont
  {Cabot}}, \bibinfo {author} {\bibfnamefont {F.}~\bibnamefont {Carollo}},\
  and\ \bibinfo {author} {\bibfnamefont {I.}~\bibnamefont {Lesanovsky}},\
  }\bibfield  {title} {\bibinfo {title} {Continuous sensing and parameter
  estimation with the boundary time crystal},\ }\href
  {https://doi.org/10.1103/PhysRevLett.132.050801} {\bibfield  {journal}
  {\bibinfo  {journal} {Phys. Rev. Lett.}\ }\textbf {\bibinfo {volume} {132}},\
  \bibinfo {pages} {050801} (\bibinfo {year} {2024})},\ \Eprint
  {https://arxiv.org/abs/2307.13277} {arXiv:2307.13277 [quant-ph]} \BibitemShut
  {NoStop}%
\bibitem [{\citenamefont {O'Connor}\ \emph {et~al.}(2026)\citenamefont
  {O'Connor}, \citenamefont {Montenegro}, \citenamefont {Albarelli},
  \citenamefont {Paris}, \citenamefont {Bayat},\ and\ \citenamefont
  {Genoni}}]{oconnor_attaining_2025}%
  \BibitemOpen
  \bibfield  {author} {\bibinfo {author} {\bibfnamefont {E.}~\bibnamefont
  {O'Connor}}, \bibinfo {author} {\bibfnamefont {V.}~\bibnamefont
  {Montenegro}}, \bibinfo {author} {\bibfnamefont {F.}~\bibnamefont
  {Albarelli}}, \bibinfo {author} {\bibfnamefont {M.~G.~A.}\ \bibnamefont
  {Paris}}, \bibinfo {author} {\bibfnamefont {A.}~\bibnamefont {Bayat}},\ and\
  \bibinfo {author} {\bibfnamefont {M.~G.}\ \bibnamefont {Genoni}},\ }\bibfield
   {title} {\bibinfo {title} {Attaining quantum sensing enhancement from
  monitored dissipative time crystals},\ }\href
  {https://doi.org/10.1038/s41534-026-01331-x} {\bibfield  {journal} {\bibinfo
  {journal} {npj Quantum Inf.}\ }\textbf {\bibinfo {volume} {12}},\ \bibinfo
  {pages} {218} (\bibinfo {year} {2026})},\ \Eprint
  {https://arxiv.org/abs/2508.15448} {arXiv:2508.15448 [quant-ph]} \BibitemShut
  {NoStop}%
\bibitem [{\citenamefont {Durkin}(2010)}]{durkin_preferred_2010}%
  \BibitemOpen
  \bibfield  {author} {\bibinfo {author} {\bibfnamefont {G.~A.}\ \bibnamefont
  {Durkin}},\ }\bibfield  {title} {\bibinfo {title} {Preferred measurements:
  Optimality and stability in quantum parameter estimation},\ }\href
  {https://doi.org/10.1088/1367-2630/12/2/023010} {\bibfield  {journal}
  {\bibinfo  {journal} {New J. Phys.}\ }\textbf {\bibinfo {volume} {12}},\
  \bibinfo {pages} {023010} (\bibinfo {year} {2010})}\BibitemShut {NoStop}%
\bibitem [{\citenamefont {Hofmann}(2011)}]{hofmann_uncertainty_2011}%
  \BibitemOpen
  \bibfield  {author} {\bibinfo {author} {\bibfnamefont {H.~F.}\ \bibnamefont
  {Hofmann}},\ }\bibfield  {title} {\bibinfo {title} {Uncertainty limits for
  quantum metrology obtained from the statistics of weak measurements},\ }\href
  {https://doi.org/10.1103/PhysRevA.83.022106} {\bibfield  {journal} {\bibinfo
  {journal} {Phys. Rev. A}\ }\textbf {\bibinfo {volume} {83}},\ \bibinfo
  {pages} {022106} (\bibinfo {year} {2011})}\BibitemShut {NoStop}%
\bibitem [{\citenamefont {Matsumoto}(2002)}]{matsumoto_new_2002}%
  \BibitemOpen
  \bibfield  {author} {\bibinfo {author} {\bibfnamefont {K.}~\bibnamefont
  {Matsumoto}},\ }\bibfield  {title} {\bibinfo {title} {A new approach to the
  {Cram\'er-Rao}-type bound of the pure-state model},\ }\href
  {https://doi.org/10.1088/0305-4470/35/13/307} {\bibfield  {journal} {\bibinfo
   {journal} {J. Phys. A: Math. Gen.}\ }\textbf {\bibinfo {volume} {35}},\
  \bibinfo {pages} {3111} (\bibinfo {year} {2002})}\BibitemShut {NoStop}%
\bibitem [{\citenamefont {Zhou}\ \emph {et~al.}(2020)\citenamefont {Zhou},
  \citenamefont {Zou},\ and\ \citenamefont {Jiang}}]{zhou_saturating_2020}%
  \BibitemOpen
  \bibfield  {author} {\bibinfo {author} {\bibfnamefont {S.}~\bibnamefont
  {Zhou}}, \bibinfo {author} {\bibfnamefont {C.-L.}\ \bibnamefont {Zou}},\ and\
  \bibinfo {author} {\bibfnamefont {L.}~\bibnamefont {Jiang}},\ }\bibfield
  {title} {\bibinfo {title} {Saturating the quantum {Cram\'er--Rao} bound using
  {LOCC}},\ }\href {https://doi.org/10.1088/2058-9565/ab71f8} {\bibfield
  {journal} {\bibinfo  {journal} {Quantum Sci. Technol.}\ }\textbf {\bibinfo
  {volume} {5}},\ \bibinfo {pages} {025005} (\bibinfo {year} {2020})},\ \Eprint
  {https://arxiv.org/abs/1809.06017} {arXiv:1809.06017} \BibitemShut {NoStop}%
\bibitem [{\citenamefont {Kiilerich}\ and\ \citenamefont
  {M{\o}lmer}(2016)}]{kiilerich_homodyne_2016}%
  \BibitemOpen
  \bibfield  {author} {\bibinfo {author} {\bibfnamefont {A.~H.}\ \bibnamefont
  {Kiilerich}}\ and\ \bibinfo {author} {\bibfnamefont {K.}~\bibnamefont
  {M{\o}lmer}},\ }\bibfield  {title} {\bibinfo {title} {Bayesian parameter
  estimation by continuous homodyne detection},\ }\href
  {https://doi.org/10.1103/PhysRevA.94.032103} {\bibfield  {journal} {\bibinfo
  {journal} {Phys. Rev. A}\ }\textbf {\bibinfo {volume} {94}},\ \bibinfo
  {pages} {032103} (\bibinfo {year} {2016})},\ \Eprint
  {https://arxiv.org/abs/1605.00902} {arXiv:1605.00902} \BibitemShut {NoStop}%
\bibitem [{\citenamefont {Mattes}\ \emph {et~al.}(2025)\citenamefont {Mattes},
  \citenamefont {Cabot}, \citenamefont {Carollo},\ and\ \citenamefont
  {Lesanovsky}}]{mattes_saturation_2025}%
  \BibitemOpen
  \bibfield  {author} {\bibinfo {author} {\bibfnamefont {R.}~\bibnamefont
  {Mattes}}, \bibinfo {author} {\bibfnamefont {A.}~\bibnamefont {Cabot}},
  \bibinfo {author} {\bibfnamefont {F.}~\bibnamefont {Carollo}},\ and\ \bibinfo
  {author} {\bibfnamefont {I.}~\bibnamefont {Lesanovsky}},\ }\bibfield  {title}
  {\bibinfo {title} {Designing open quantum systems for enabling
  quantum-enhanced sensing through classical measurements},\ }\href
  {https://doi.org/10.1103/5gh9-nmv8} {\bibfield  {journal} {\bibinfo
  {journal} {Phys. Rev. Lett.}\ }\textbf {\bibinfo {volume} {135}},\ \bibinfo
  {pages} {230402} (\bibinfo {year} {2025})},\ \Eprint
  {https://arxiv.org/abs/2505.08756} {arXiv:2505.08756 [quant-ph]} \BibitemShut
  {NoStop}%
\bibitem [{\citenamefont {Lee}\ \emph {et~al.}(2025)\citenamefont {Lee},
  \citenamefont {Belyansky}, \citenamefont {Jiang},\ and\ \citenamefont
  {Clerk}}]{lee_timescales_2025}%
  \BibitemOpen
  \bibfield  {author} {\bibinfo {author} {\bibfnamefont {G.}~\bibnamefont
  {Lee}}, \bibinfo {author} {\bibfnamefont {R.}~\bibnamefont {Belyansky}},
  \bibinfo {author} {\bibfnamefont {L.}~\bibnamefont {Jiang}},\ and\ \bibinfo
  {author} {\bibfnamefont {A.~A.}\ \bibnamefont {Clerk}},\ }\href@noop {}
  {\bibinfo {title} {Timescales, squeezing and {Heisenberg} scalings in
  many-body continuous sensing}} (\bibinfo {year} {2025}),\ \Eprint
  {https://arxiv.org/abs/2505.04591} {arXiv:2505.04591 [quant-ph]} \BibitemShut
  {NoStop}%
\bibitem [{\citenamefont {Belliardo}\ \emph {et~al.}(2026)\citenamefont
  {Belliardo}, \citenamefont {Chu}, \citenamefont {Koppenh{\"o}fer},\ and\
  \citenamefont {Clerk}}]{belliardo_extracting_2026}%
  \BibitemOpen
  \bibfield  {author} {\bibinfo {author} {\bibfnamefont {F.}~\bibnamefont
  {Belliardo}}, \bibinfo {author} {\bibfnamefont {A.}~\bibnamefont {Chu}},
  \bibinfo {author} {\bibfnamefont {M.}~\bibnamefont {Koppenh{\"o}fer}},\ and\
  \bibinfo {author} {\bibfnamefont {A.~A.}\ \bibnamefont {Clerk}},\ }\bibfield
  {title} {\bibinfo {title} {Extracting information from a superradiant burst
  using simple measurements},\ }\href {https://doi.org/10.1103/1m4s-kky2}
  {\bibfield  {journal} {\bibinfo  {journal} {PRX Quantum}\ }\textbf {\bibinfo
  {volume} {7}},\ \bibinfo {pages} {043029} (\bibinfo {year} {2026})},\ \Eprint
  {https://arxiv.org/abs/2603.13130} {arXiv:2603.13130 [quant-ph]} \BibitemShut
  {NoStop}%
\bibitem [{\citenamefont {Mattes}\ \emph {et~al.}(2026)\citenamefont {Mattes},
  \citenamefont {Lesanovsky},\ and\ \citenamefont
  {Cabot}}]{mattes_intermittency_2026}%
  \BibitemOpen
  \bibfield  {author} {\bibinfo {author} {\bibfnamefont {R.}~\bibnamefont
  {Mattes}}, \bibinfo {author} {\bibfnamefont {I.}~\bibnamefont {Lesanovsky}},\
  and\ \bibinfo {author} {\bibfnamefont {A.}~\bibnamefont {Cabot}},\
  }\href@noop {} {\bibinfo {title} {Intermittency and metastable dark states as
  a resource for continuous sensing}} (\bibinfo {year} {2026}),\ \Eprint
  {https://arxiv.org/abs/2605.26923} {arXiv:2605.26923 [quant-ph]} \BibitemShut
  {NoStop}%
\bibitem [{\citenamefont {Girotti}\ \emph {et~al.}(2025)\citenamefont
  {Girotti}, \citenamefont {Godley},\ and\ \citenamefont {Gu{\c t}{\u
  a}}}]{girotti_estimating_2025}%
  \BibitemOpen
  \bibfield  {author} {\bibinfo {author} {\bibfnamefont {F.}~\bibnamefont
  {Girotti}}, \bibinfo {author} {\bibfnamefont {A.}~\bibnamefont {Godley}},\
  and\ \bibinfo {author} {\bibfnamefont {M.}~\bibnamefont {Gu{\c t}{\u a}}},\
  }\bibfield  {title} {\bibinfo {title} {Estimating quantum {Markov} chains
  using coherent absorber post-processing and pattern counting estimator},\
  }\href {https://doi.org/10.22331/q-2025-08-27-1835} {\bibfield  {journal}
  {\bibinfo  {journal} {Quantum}\ }\textbf {\bibinfo {volume} {9}},\ \bibinfo
  {pages} {1835} (\bibinfo {year} {2025})},\ \Eprint
  {https://arxiv.org/abs/2408.00626} {arXiv:2408.00626} \BibitemShut {NoStop}%
\bibitem [{\citenamefont {Yang}\ \emph {et~al.}(2023)\citenamefont {Yang},
  \citenamefont {Huelga},\ and\ \citenamefont {Plenio}}]{yang_efficient_2023}%
  \BibitemOpen
  \bibfield  {author} {\bibinfo {author} {\bibfnamefont {D.}~\bibnamefont
  {Yang}}, \bibinfo {author} {\bibfnamefont {S.~F.}\ \bibnamefont {Huelga}},\
  and\ \bibinfo {author} {\bibfnamefont {M.~B.}\ \bibnamefont {Plenio}},\
  }\bibfield  {title} {\bibinfo {title} {Efficient information retrieval for
  sensing via continuous measurement},\ }\href
  {https://doi.org/10.1103/PhysRevX.13.031012} {\bibfield  {journal} {\bibinfo
  {journal} {Phys. Rev. X}\ }\textbf {\bibinfo {volume} {13}},\ \bibinfo
  {pages} {031012} (\bibinfo {year} {2023})},\ \Eprint
  {https://arxiv.org/abs/2209.08777} {arXiv:2209.08777} \BibitemShut {NoStop}%
\bibitem [{\citenamefont {Li}\ \emph {et~al.}(2026)\citenamefont {Li},
  \citenamefont {Yang},\ and\ \citenamefont {M{\o}lmer}}]{li_achieving_2026}%
  \BibitemOpen
  \bibfield  {author} {\bibinfo {author} {\bibfnamefont {Y.}~\bibnamefont
  {Li}}, \bibinfo {author} {\bibfnamefont {F.}~\bibnamefont {Yang}},\ and\
  \bibinfo {author} {\bibfnamefont {K.}~\bibnamefont {M{\o}lmer}},\ }\href@noop
  {} {\bibinfo {title} {Achieving the quantum limits with twin-field sensors}}
  (\bibinfo {year} {2026}),\ \Eprint {https://arxiv.org/abs/2609.07517}
  {arXiv:2609.07517 [quant-ph]} \BibitemShut {NoStop}%
\bibitem [{\citenamefont {Godley}\ and\ \citenamefont {Gu{\c t}{\u
  a}}(2023)}]{godley_guta_2023}%
  \BibitemOpen
  \bibfield  {author} {\bibinfo {author} {\bibfnamefont {A.}~\bibnamefont
  {Godley}}\ and\ \bibinfo {author} {\bibfnamefont {M.}~\bibnamefont {Gu{\c
  t}{\u a}}},\ }\bibfield  {title} {\bibinfo {title} {Adaptive measurement
  filter: efficient strategy for optimal estimation of quantum {Markov}
  chains},\ }\href {https://doi.org/10.22331/q-2023-04-06-973} {\bibfield
  {journal} {\bibinfo  {journal} {Quantum}\ }\textbf {\bibinfo {volume} {7}},\
  \bibinfo {pages} {973} (\bibinfo {year} {2023})},\ \Eprint
  {https://arxiv.org/abs/2204.08964} {arXiv:2204.08964} \BibitemShut {NoStop}%
\bibitem [{\citenamefont {Ciccarello}\ \emph {et~al.}(2022)\citenamefont
  {Ciccarello}, \citenamefont {Lorenzo}, \citenamefont {Giovannetti},\ and\
  \citenamefont {Palma}}]{ciccarello_collision_2022}%
  \BibitemOpen
  \bibfield  {author} {\bibinfo {author} {\bibfnamefont {F.}~\bibnamefont
  {Ciccarello}}, \bibinfo {author} {\bibfnamefont {S.}~\bibnamefont {Lorenzo}},
  \bibinfo {author} {\bibfnamefont {V.}~\bibnamefont {Giovannetti}},\ and\
  \bibinfo {author} {\bibfnamefont {G.~M.}\ \bibnamefont {Palma}},\ }\bibfield
  {title} {\bibinfo {title} {Quantum collision models: Open system dynamics
  from repeated interactions},\ }\href
  {https://doi.org/10.1016/j.physrep.2022.01.001} {\bibfield  {journal}
  {\bibinfo  {journal} {Phys. Rep.}\ }\textbf {\bibinfo {volume} {954}},\
  \bibinfo {pages} {1} (\bibinfo {year} {2022})},\ \Eprint
  {https://arxiv.org/abs/2106.11974} {arXiv:2106.11974} \BibitemShut {NoStop}%
\bibitem [{\citenamefont {Berry}(1984)}]{berry_quantal_1984}%
  \BibitemOpen
  \bibfield  {author} {\bibinfo {author} {\bibfnamefont {M.~V.}\ \bibnamefont
  {Berry}},\ }\bibfield  {title} {\bibinfo {title} {Quantal phase factors
  accompanying adiabatic changes},\ }\href
  {https://doi.org/10.1098/rspa.1984.0023} {\bibfield  {journal} {\bibinfo
  {journal} {Proc. R. Soc. Lond. A}\ }\textbf {\bibinfo {volume} {392}},\
  \bibinfo {pages} {45} (\bibinfo {year} {1984})}\BibitemShut {NoStop}%
\bibitem [{\citenamefont {O'Connor}\ \emph {et~al.}(2024)\citenamefont
  {O'Connor}, \citenamefont {Campbell},\ and\ \citenamefont
  {Landi}}]{oconnor_fisher_2024}%
  \BibitemOpen
  \bibfield  {author} {\bibinfo {author} {\bibfnamefont {E.}~\bibnamefont
  {O'Connor}}, \bibinfo {author} {\bibfnamefont {S.}~\bibnamefont {Campbell}},\
  and\ \bibinfo {author} {\bibfnamefont {G.~T.}\ \bibnamefont {Landi}},\
  }\bibfield  {title} {\bibinfo {title} {Fisher information rates in
  sequentially measured quantum systems},\ }\href
  {https://doi.org/10.1088/1367-2630/ad345c} {\bibfield  {journal} {\bibinfo
  {journal} {New J. Phys.}\ }\textbf {\bibinfo {volume} {26}},\ \bibinfo
  {pages} {033048} (\bibinfo {year} {2024})},\ \Eprint
  {https://arxiv.org/abs/2401.06543} {arXiv:2401.06543} \BibitemShut {NoStop}%
\bibitem [{\citenamefont {Braunstein}\ and\ \citenamefont
  {Caves}(1994)}]{braunstein_statistical_1994}%
  \BibitemOpen
  \bibfield  {author} {\bibinfo {author} {\bibfnamefont {S.~L.}\ \bibnamefont
  {Braunstein}}\ and\ \bibinfo {author} {\bibfnamefont {C.~M.}\ \bibnamefont
  {Caves}},\ }\bibfield  {title} {\bibinfo {title} {Statistical distance and
  the geometry of quantum states},\ }\href
  {https://doi.org/10.1103/PhysRevLett.72.3439} {\bibfield  {journal} {\bibinfo
   {journal} {Phys. Rev. Lett.}\ }\textbf {\bibinfo {volume} {72}},\ \bibinfo
  {pages} {3439} (\bibinfo {year} {1994})}\BibitemShut {NoStop}%
\bibitem [{\citenamefont {Combes}\ \emph {et~al.}(2014)\citenamefont {Combes},
  \citenamefont {Ferrie}, \citenamefont {Jiang},\ and\ \citenamefont
  {Caves}}]{combes_limits_2014}%
  \BibitemOpen
  \bibfield  {author} {\bibinfo {author} {\bibfnamefont {J.}~\bibnamefont
  {Combes}}, \bibinfo {author} {\bibfnamefont {C.}~\bibnamefont {Ferrie}},
  \bibinfo {author} {\bibfnamefont {Z.}~\bibnamefont {Jiang}},\ and\ \bibinfo
  {author} {\bibfnamefont {C.~M.}\ \bibnamefont {Caves}},\ }\bibfield  {title}
  {\bibinfo {title} {Quantum limits on postselected, probabilistic quantum
  metrology},\ }\href {https://doi.org/10.1103/PhysRevA.89.052117} {\bibfield
  {journal} {\bibinfo  {journal} {Phys. Rev. A}\ }\textbf {\bibinfo {volume}
  {89}},\ \bibinfo {pages} {052117} (\bibinfo {year} {2014})},\ \Eprint
  {https://arxiv.org/abs/1309.6620} {arXiv:1309.6620 [quant-ph]} \BibitemShut
  {NoStop}%
\bibitem [{\citenamefont {Andr\'e}\ \emph {et~al.}(2026)\citenamefont
  {Andr\'e}, \citenamefont {Bakhshinezhad}, \citenamefont {Potts},
  \citenamefont {Correa},\ and\ \citenamefont
  {Mehboudi}}]{andre_parameter_2026}%
  \BibitemOpen
  \bibfield  {author} {\bibinfo {author} {\bibfnamefont {E.~L.}\ \bibnamefont
  {Andr\'e}}, \bibinfo {author} {\bibfnamefont {P.}~\bibnamefont
  {Bakhshinezhad}}, \bibinfo {author} {\bibfnamefont {P.~P.}\ \bibnamefont
  {Potts}}, \bibinfo {author} {\bibfnamefont {L.~A.}\ \bibnamefont {Correa}},\
  and\ \bibinfo {author} {\bibfnamefont {M.}~\bibnamefont {Mehboudi}},\
  }\href@noop {} {\bibinfo {title} {Parameter estimation in a continuously
  monitored non-{Markovian} quantum system}} (\bibinfo {year} {2026}),\ \Eprint
  {https://arxiv.org/abs/2607.15978} {arXiv:2607.15978 [quant-ph]} \BibitemShut
  {NoStop}%
\bibitem [{\citenamefont {Schumann}\ \emph {et~al.}(2026)\citenamefont
  {Schumann}, \citenamefont {Mattes}, \citenamefont {Cabot}, \citenamefont
  {Lesanovsky},\ and\ \citenamefont {Solanki}}]{schumann_nonmarkovianity_2026}%
  \BibitemOpen
  \bibfield  {author} {\bibinfo {author} {\bibfnamefont {J.~C.}\ \bibnamefont
  {Schumann}}, \bibinfo {author} {\bibfnamefont {R.}~\bibnamefont {Mattes}},
  \bibinfo {author} {\bibfnamefont {A.}~\bibnamefont {Cabot}}, \bibinfo
  {author} {\bibfnamefont {I.}~\bibnamefont {Lesanovsky}},\ and\ \bibinfo
  {author} {\bibfnamefont {P.}~\bibnamefont {Solanki}},\ }\href@noop {}
  {\bibinfo {title} {Non-markovianity as a resource for continuous sensing}}
  (\bibinfo {year} {2026}),\ \Eprint {https://arxiv.org/abs/2612.30898}
  {arXiv:2612.30898 [cond-mat.stat-mech]} \BibitemShut {NoStop}%
\bibitem [{\citenamefont {Wiseman}\ and\ \citenamefont
  {Brady}(2000)}]{wiseman_robust_2000}%
  \BibitemOpen
  \bibfield  {author} {\bibinfo {author} {\bibfnamefont {H.~M.}\ \bibnamefont
  {Wiseman}}\ and\ \bibinfo {author} {\bibfnamefont {Z.}~\bibnamefont
  {Brady}},\ }\bibfield  {title} {\bibinfo {title} {Robust unravelings for
  resonance fluorescence},\ }\href {https://doi.org/10.1103/PhysRevA.62.023805}
  {\bibfield  {journal} {\bibinfo  {journal} {Phys. Rev. A}\ }\textbf {\bibinfo
  {volume} {62}},\ \bibinfo {pages} {023805} (\bibinfo {year} {2000})},\
  \Eprint {https://arxiv.org/abs/quant-ph/0002064} {arXiv:quant-ph/0002064}
  \BibitemShut {NoStop}%
\bibitem [{\citenamefont {Vivas-Via{\~n}a}\ and\ \citenamefont
  {S{\'a}nchez~Mu{\~n}oz}(2026)}]{vivasviana_spectral_2025}%
  \BibitemOpen
  \bibfield  {author} {\bibinfo {author} {\bibfnamefont {A.}~\bibnamefont
  {Vivas-Via{\~n}a}}\ and\ \bibinfo {author} {\bibfnamefont {C.}~\bibnamefont
  {S{\'a}nchez~Mu{\~n}oz}},\ }\bibfield  {title} {\bibinfo {title} {Quantum
  metrology through spectral measurements in quantum optics},\ }\href
  {https://doi.org/10.1103/xrgc-lrj8} {\bibfield  {journal} {\bibinfo
  {journal} {PRX Quantum}\ }\textbf {\bibinfo {volume} {7}},\ \bibinfo {pages}
  {010346} (\bibinfo {year} {2026})},\ \Eprint
  {https://arxiv.org/abs/2509.04300} {arXiv:2509.04300} \BibitemShut {NoStop}%
\bibitem [{\citenamefont {Girotti}\ \emph {et~al.}(2024)\citenamefont
  {Girotti}, \citenamefont {Godley},\ and\ \citenamefont {Gu{\c t}{\u
  a}}}]{girotti_displaced_2024}%
  \BibitemOpen
  \bibfield  {author} {\bibinfo {author} {\bibfnamefont {F.}~\bibnamefont
  {Girotti}}, \bibinfo {author} {\bibfnamefont {A.}~\bibnamefont {Godley}},\
  and\ \bibinfo {author} {\bibfnamefont {M.}~\bibnamefont {Gu{\c t}{\u a}}},\
  }\bibfield  {title} {\bibinfo {title} {Optimal estimation of pure states with
  displaced-null measurements},\ }\href
  {https://doi.org/10.1088/1751-8121/ad4c2b} {\bibfield  {journal} {\bibinfo
  {journal} {J. Phys. A: Math. Theor.}\ }\textbf {\bibinfo {volume} {57}},\
  \bibinfo {pages} {245304} (\bibinfo {year} {2024})},\ \Eprint
  {https://arxiv.org/abs/2310.06767} {arXiv:2310.06767} \BibitemShut {NoStop}%
\bibitem [{\citenamefont {Avagyan}\ \emph {et~al.}(2026)\citenamefont
  {Avagyan}, \citenamefont {Knill},\ and\ \citenamefont
  {Glancy}}]{avagyan_homodyne_2026}%
  \BibitemOpen
  \bibfield  {author} {\bibinfo {author} {\bibfnamefont {A.}~\bibnamefont
  {Avagyan}}, \bibinfo {author} {\bibfnamefont {E.}~\bibnamefont {Knill}},\
  and\ \bibinfo {author} {\bibfnamefont {S.}~\bibnamefont {Glancy}},\
  }\href@noop {} {\bibinfo {title} {Analysis of a homodyne-like measurement
  scheme using photon counters and weak local oscillator}} (\bibinfo {year}
  {2026}),\ \Eprint {https://arxiv.org/abs/2611.23968} {arXiv:2611.23968
  [quant-ph]} \BibitemShut {NoStop}%
\bibitem [{\citenamefont {Khan}\ \emph {et~al.}(2025)\citenamefont {Khan},
  \citenamefont {Albarelli},\ and\ \citenamefont {Datta}}]{khan_tensor_2025}%
  \BibitemOpen
  \bibfield  {author} {\bibinfo {author} {\bibfnamefont {A.}~\bibnamefont
  {Khan}}, \bibinfo {author} {\bibfnamefont {F.}~\bibnamefont {Albarelli}},\
  and\ \bibinfo {author} {\bibfnamefont {A.}~\bibnamefont {Datta}},\ }\bibfield
   {title} {\bibinfo {title} {Tensor network approach to sensing quantum
  light-matter interactions},\ }\href {https://doi.org/10.1103/ljh3-3l4j}
  {\bibfield  {journal} {\bibinfo  {journal} {PRX Quantum}\ }\textbf {\bibinfo
  {volume} {6}},\ \bibinfo {pages} {040343} (\bibinfo {year} {2025})},\ \Eprint
  {https://arxiv.org/abs/2504.12399} {arXiv:2504.12399 [quant-ph]} \BibitemShut
  {NoStop}%
\bibitem [{\citenamefont {Yang}\ \emph {et~al.}(2026)\citenamefont {Yang},
  \citenamefont {Ketkar}, \citenamefont {Audenaert}, \citenamefont {Huelga},\
  and\ \citenamefont {Plenio}}]{yang_noisy_2026}%
  \BibitemOpen
  \bibfield  {author} {\bibinfo {author} {\bibfnamefont {D.}~\bibnamefont
  {Yang}}, \bibinfo {author} {\bibfnamefont {M.}~\bibnamefont {Ketkar}},
  \bibinfo {author} {\bibfnamefont {K.}~\bibnamefont {Audenaert}}, \bibinfo
  {author} {\bibfnamefont {S.~F.}\ \bibnamefont {Huelga}},\ and\ \bibinfo
  {author} {\bibfnamefont {M.~B.}\ \bibnamefont {Plenio}},\ }\bibfield  {title}
  {\bibinfo {title} {Quantum {Cram\'er--Rao} precision limit of noisy
  continuous sensing},\ }\href {https://doi.org/10.1103/ltfw-4fwn} {\bibfield
  {journal} {\bibinfo  {journal} {Phys. Rev. Lett.}\ }\textbf {\bibinfo
  {volume} {136}},\ \bibinfo {pages} {070802} (\bibinfo {year} {2026})},\
  \Eprint {https://arxiv.org/abs/2504.12400} {arXiv:2504.12400 [quant-ph]}
  \BibitemShut {NoStop}%
\bibitem [{\citenamefont {Horn}(1954)}]{horn_doubly_1954}%
  \BibitemOpen
  \bibfield  {author} {\bibinfo {author} {\bibfnamefont {A.}~\bibnamefont
  {Horn}},\ }\bibfield  {title} {\bibinfo {title} {Doubly stochastic matrices
  and the diagonal of a rotation matrix},\ }\href
  {https://doi.org/10.2307/2372705} {\bibfield  {journal} {\bibinfo  {journal}
  {Amer. J. Math.}\ }\textbf {\bibinfo {volume} {76}},\ \bibinfo {pages} {620}
  (\bibinfo {year} {1954})}\BibitemShut {NoStop}%
\bibitem [{\citenamefont {Davies}\ and\ \citenamefont
  {Higham}(2000)}]{davies_higham_2000}%
  \BibitemOpen
  \bibfield  {author} {\bibinfo {author} {\bibfnamefont {P.~I.}\ \bibnamefont
  {Davies}}\ and\ \bibinfo {author} {\bibfnamefont {N.~J.}\ \bibnamefont
  {Higham}},\ }\bibfield  {title} {\bibinfo {title} {Numerically stable
  generation of correlation matrices and their factors},\ }\href
  {https://doi.org/10.1023/A:1022384216930} {\bibfield  {journal} {\bibinfo
  {journal} {BIT Numer. Math.}\ }\textbf {\bibinfo {volume} {40}},\ \bibinfo
  {pages} {640} (\bibinfo {year} {2000})}\BibitemShut {NoStop}%
\bibitem [{\citenamefont {Al-Mohy}\ and\ \citenamefont
  {Higham}(2009)}]{almohy_frechet_2009}%
  \BibitemOpen
  \bibfield  {author} {\bibinfo {author} {\bibfnamefont {A.~H.}\ \bibnamefont
  {Al-Mohy}}\ and\ \bibinfo {author} {\bibfnamefont {N.~J.}\ \bibnamefont
  {Higham}},\ }\bibfield  {title} {\bibinfo {title} {Computing the {Fr\'echet}
  derivative of the matrix exponential, with an application to condition number
  estimation},\ }\href {https://doi.org/10.1137/080716426} {\bibfield
  {journal} {\bibinfo  {journal} {SIAM J. Matrix Anal. Appl.}\ }\textbf
  {\bibinfo {volume} {30}},\ \bibinfo {pages} {1639} (\bibinfo {year}
  {2009})}\BibitemShut {NoStop}%
\end{thebibliography}%

\clearpage
\appendix
\setcounter{secnumdepth}{3}
\widetext

\begin{center}\textbf{Appendices}\end{center}

\section{Derivation of the QFI decomposition}
\label{app:budget}

We derive Eq.~\eqref{eq:budget} by expanding the final joint state over measurement records. The record vector introduced in the main text is
\begin{equation}
\ket{r_k}=\bigotimes_{\ell=1}^{k}\ket{u_{j_\ell\mid r_{\ell-1}}},
\label{eq:recordvec}
\end{equation}
where $\ket{u_{j_\ell\mid r_{\ell-1}}}$ is the basis vector for outcome $j_\ell$ chosen on $E_\ell$ given prior record $r_{\ell-1}$. Writing $\ket{\tilde\psi_{r_k}^{(N)}}=(\bra{r_k}\otimes\id)\ket{\Psi_\lambda^{(N)}}$ for the unnormalized conditional state gives $p_{r_k}=\|\tilde\psi_{r_k}^{(N)}\|^2$ and $\ket{\psi_{r_k}^{(N)}}=\ket{\tilde\psi_{r_k}^{(N)}}/\sqrt{p_{r_k}}$.

Although each $\ket{r_k}$ is simply a product of bin vectors, the adaptive basis choices prevent the set $\{\ket{r_k}\}$ from forming a tensor-product basis. It remains orthonormal, since any two distinct records will differ at some step where they select orthogonal vectors from the same measurement basis. Summing over the final outcome $j_k$ and applying induction on $k$ yields
\begin{equation}
\begin{aligned}
\sum_{r_k}\ket{r_k}\bra{r_k}
&=\sum_{r_{k-1}}\ket{r_{k-1}}\bra{r_{k-1}}\otimes
\sum_{j_k}\ket{u_{j_k\mid r_{k-1}}}\bra{u_{j_k\mid r_{k-1}}}\\
&=\id_{E_1}\otimes\cdots\otimes\id_{E_k}.
\end{aligned}
\label{eq:condres}
\end{equation}
Inserting Eq.~\eqref{eq:condres} gives $\ket{\Psi_\lambda^{(N)}}=\sum_{r_k}\ket{r_k}\otimes\ket{\tilde\psi_{r_k}^{(N)}}$ (up to tensor-factor reordering), where the summands are mutually orthogonal because $\{\ket{r_k}\}$ is orthonormal.

Differentiating $\ket{\tilde\psi_{r_k}^{(N)}}=\sqrt{p_{r_k}}\ket{\psi_{r_k}^{(N)}}$ with the record vectors held fixed, and using $\Re\ip{\psi}{\partial_\lambda\psi}=0$ for any normalized state, yields
\begin{equation}
\ip{\tilde\psi_{r_k}^{(N)}}{\partial_\lambda\tilde\psi_{r_k}^{(N)}}
=\tfrac12\partial_\lambda p_{r_k}+i p_{r_k}\beta_{r_k}^{(N)}.
\label{eq:firstmoment}
\end{equation}
For the same reason, the cross term in the squared norm of $\ket{\partial_\lambda\tilde\psi_{r_k}^{(N)}}$ vanishes, giving
\begin{equation}
\ip{\partial_\lambda\tilde\psi_{r_k}^{(N)}}{\partial_\lambda\tilde\psi_{r_k}^{(N)}}
=p_{r_k}\left[\frac14\left(\frac{\partial_\lambda p_{r_k}}{p_{r_k}}\right)^2
+\frac14 F(\psi_{r_k}^{(N)})+\big(\beta_{r_k}^{(N)}\big)^2\right].
\label{eq:secondmoment}
\end{equation}
Because the record vectors are orthonormal and parameter independent, $\ip{\Psi}{\partial_\lambda\Psi}$ and $\ip{\partial_\lambda\Psi}{\partial_\lambda\Psi}$ (with $\Psi=\Psi_\lambda^{(N)}$) are the sums over $r_k$ of Eqs.~\eqref{eq:firstmoment} and \eqref{eq:secondmoment}. Since $\sum_{r_k}\partial_\lambda p_{r_k}=0$, the first sum equals $i\Ee_{r_k}[\beta_{r_k}^{(N)}]$. Substituting both sums into $\Fglob_N=4\big(\ip{\partial_\lambda\Psi}{\partial_\lambda\Psi}-|\ip{\Psi}{\partial_\lambda\Psi}|^2\big)$ gives Eq.~\eqref{eq:budget}.

Under the smoothness and locally constant-support assumptions stated in the main text, any outcome with zero probability at $\lambda_0$ vanishes throughout a neighborhood of $\lambda_0$ and drops out of the sums. Measuring $\cos\lambda\ket0+\sin\lambda\ket1$ in the $\{\ket0,\ket1\}$ basis at $\lambda_0=0$ violates constant support because the $\ket1$ outcome vanishes only at that isolated point; such cases require a separate limiting analysis.

\section{Connection increments and a zero-diagonal basis}
\label{app:construction}

We first quantify how a single measurement increases the connection variance and then construct a basis that eliminates this increment. Fix $N$, $k$, and the record $r_k$, and abbreviate $\psi=\psi_{r_k}^{(N)}$, $\beta=\beta_{r_k}^{(N)}$, and $R,C,W,X=R_{r_k},C_{r_k},W_{r_k},X_{r_k}$ throughout this section. These operators act on the next bin, of dimension $m=\dim\mathcal H_{E_{k+1}}$. Ordering the Hilbert space as
\begin{equation}
\mathcal H_{E_{k+1}}\otimes\mathcal H_{\mathrm{rest}},\qquad
\mathcal H_{\mathrm{rest}}=\mathcal H_S\otimes\mathcal H_{E_{k+2}}\otimes\cdots\otimes\mathcal H_{E_N},
\label{eq:reorder}
\end{equation}
let $\{\ket{f_\alpha}\}=\{\ket{f_\alpha^{(k+1)}}\}$ be a parameter-independent reference basis on $E_{k+1}$. Expanding $\ket\psi$ in this basis with unnormalized components $\ket{\tilde\psi_\alpha}=(\bra{f_\alpha}\otimes\id)\ket\psi$ gives the matrix elements
\begin{equation}
R_{\alpha\alpha'}=\ip{\tilde\psi_{\alpha'}}{\tilde\psi_\alpha},\qquad
C_{\alpha\alpha'}=\ip{\tilde\psi_{\alpha'}}{\partial_\lambda\tilde\psi_\alpha}.
\label{eq:RCdef}
\end{equation}
As a Gram matrix, $R$ is positive semidefinite, and completeness of the reference basis gives $\Tr R=1$, $\Tr C=\ip\psi{\partial_\lambda\psi}$, and $\Tr W=\beta$.

For outcome $j$ of measurement $k+1$ with vector $\ket u=\ket{u_{j\mid r_k}}$, we have $(\bra u\otimes\id)\ket\psi=\ket{\tilde\psi_{r_{k+1}}^{(N)}}/\sqrt{p_{r_k}}$, so that
\begin{equation}
\me uCu
=\frac{\ip{\tilde\psi_{r_{k+1}}^{(N)}}{\partial_\lambda\tilde\psi_{r_{k+1}}^{(N)}}}{p_{r_k}}
-\frac{\partial_\lambda p_{r_k}}{2p_{r_k}}p(j\mid r_k).
\label{eq:Cdiag}
\end{equation}
Because the last term is real, combining Eq.~\eqref{eq:RCdef} with the imaginary part of Eq.~\eqref{eq:Cdiag} yields
\begin{equation}
\me uRu=p(j\mid r_k),\qquad
\me uWu=p(j\mid r_k)\beta_{r_{k+1}}^{(N)}.
\end{equation}
Subtracting $\beta\me uRu$ gives $\me uXu=p(j\mid r_k)\big(\beta_{r_{k+1}}^{(N)}-\beta\big)$, as in the main text. Squaring and averaging over the outcome of measurement $k+1$ gives
\begin{equation}
\Ee\!\left[\big(\beta_{r_{k+1}}^{(N)}-\beta_{r_k}^{(N)}\big)^2\mid r_k\right]
=\sum_j p(j\mid r_k)\big(\beta_{(r_k,j)}^{(N)}-\beta_{r_k}^{(N)}\big)^2
=\sum_j\frac{\me{u_{j\mid r_k}}{X_{r_k}}{u_{j\mid r_k}}^2}{p(j\mid r_k)},
\label{eq:nodeleak}
\end{equation}
summed over positive-probability outcomes of measurement $k+1$. Because $\Tr X_{r_k}=0$, the connection increment has zero conditional mean at fixed $r_k$, making $\beta_{r_k}^{(N)}$ a martingale. Increments at distinct steps are therefore uncorrelated, so averaging Eq.~\eqref{eq:nodeleak} over $r_k$ gives the variance added by measurement $k+1$, and summing these nonnegative terms over $k=0,\ldots,N-1$ yields $\Var_{r_N}(\beta^S_{r_N})$, since $\beta_{r_0}^{(N)}$ is deterministic and $\beta_{r_N}^{(N)}=\beta^S_{r_N}$.

To construct a zero-diagonal basis of a nonzero traceless Hermitian matrix $X$, note that its extreme eigenvalues satisfy $x_+>0>x_-$. Combining their eigenvectors into
\begin{equation}
\ket v=\sqrt{\frac{|x_-|}{x_++|x_-|}}\ket{x_+}
+\sqrt{\frac{x_+}{x_++|x_-|}}\ket{x_-},\qquad \me vXv=0,
\label{eq:isovec}
\end{equation}
ensures that the projection onto the orthogonal complement, $P_vXP_v$ with $P_v=\id-\ket v\bra v$, remains traceless: $\Tr(P_vXP_v)=\Tr X-\me vXv=0$. Iterating this step produces a zero-diagonal basis (and if $X=0$, any orthonormal basis suffices). This construction follows Ref.~\cite{zhou_saturating_2020}; existence also follows from Schur--Horn majorization~\cite{horn_doubly_1954}.

\begin{algorithm}[zero-diagonal basis of a traceless Hermitian $X$]
\label{alg}
\ \\[-1.1em]
\begin{enumerate}\setlength\itemsep{1pt}
\item[] Start with the full space $\CC^m$.
\item Diagonalize the projection of $X$ onto the remaining subspace. If it is nonzero, apply Eq.~\eqref{eq:isovec} to its extreme eigenvectors to form a zero-diagonal unit vector; otherwise choose any unit vector in that subspace.
\item Output the vector and restrict to its orthogonal complement. Repeat until a one-dimensional subspace remains, then output its unit vector.
\item[] The resulting orthonormal basis satisfies $\me{u_j}X{u_j}=0$ for all $j$ (full saturation additionally requires locally constant outcome support).
\end{enumerate}
\end{algorithm}

Repeated projection and dense diagonalization in Algorithm~\ref{alg} scale as $O(m^4)$, though faster constructions exist~\cite{davies_higham_2000}. For two-level bins, we measure along the axis $\hat n\perp\bm w$ closest to the photon-counting axis $\hat z$.

Setting $\ket{(\partial_\lambda\psi)_\perp}=\ket{\partial_\lambda\psi}-\ket\psi\ip\psi{\partial_\lambda\psi}$, we find that tracing $\mathcal H_{\mathrm{rest}}$ out of the anti-Hermitian operator $\ket\psi\bra{(\partial_\lambda\psi)_\perp}-\ket{(\partial_\lambda\psi)_\perp}\bra\psi$ gives $-2iX$. The zero-diagonal condition on $X$ therefore coincides with the local pure-state saturation criterion of Ref.~\cite{zhou_saturating_2020} and its stationary system--absorber counterpart in Ref.~\cite{godley_guta_2023}.

\section{The compensator}
\label{app:compensator}

We assume that each bin starts in $\ket0$ and that the step unitaries $U_k$ do not depend on the record. The full connection and the matrices $R$ and $C$ then follow from the current system state and the remaining interactions.

Define the reference Kraus operators $K_\alpha^{(k+1)}$ with respect to a fixed, parameter-independent basis $\{\ket{f_\alpha^{(k+1)}}\}$ via $U_{k+1}(\ket\xi\otimes\ket0)=\sum_\alpha K_\alpha^{(k+1)}\ket\xi\otimes\ket{f_\alpha^{(k+1)}}$. Measuring outcome $j$ along $\ket{u_{j\mid r_k}}=\sum_\alpha u_{\alpha j\mid r_k}\ket{f_\alpha^{(k+1)}}$ applies $M_{j\mid r_k}=\sum_\alpha u_{\alpha j\mid r_k}^{*}K_\alpha^{(k+1)}$ to the system, with the expansion coefficients held fixed under $\partial_\lambda$; these operators propagate $\ket{\tilde\chi_{r_k}}$ and $\ket{\partial_\lambda\tilde\chi_{r_k}}$ from step to step (Algorithm~\ref{alg:readout}).

The remaining interactions after measurement $k$ define the isometry
\begin{equation}
V_k\ket\xi:=U_N\cdots U_{k+1}
\big(\ket\xi\otimes\ket0_{k+1}\otimes\cdots\otimes\ket0_N\big),
\qquad V_k^\dagger V_k=\id,\quad V_N=\id,
\label{eq:Vdef}
\end{equation}
which maps a system state at step $k$ to the joint state of $S$ and bins $E_{k+1},\ldots,E_N$ at step $N$. Differentiating $V_k^\dagger V_k=\id$ confirms that $G_k$ [Eq.~\eqref{eq:Gdef}] is anti-Hermitian. Substituting $V_k\ket\xi=\sum_\alpha V_{k+1}K_\alpha^{(k+1)}\ket\xi\otimes\ket{f_\alpha^{(k+1)}}$ and using $V_{k+1}^\dagger V_{k+1}=\id$ yields the backward recursion of Eq.~\eqref{eq:compensator}, which is invariant under changes of the fixed reference basis and requires a single backward pass prior to the experiment.

Differentiating Eq.~\eqref{eq:truebranch} gives the full connection in terms of the unnormalized system state, with $p_{r_k}=\|\tilde\chi_{r_k}\|^2$:
\begin{equation}
\beta_{r_k}^{(N)}
=\frac{\Im\left[\ip{\tilde\chi_{r_k}}{\partial_\lambda\tilde\chi_{r_k}}
+\me{\tilde\chi_{r_k}}{G_k}{\tilde\chi_{r_k}}\right]}{p_{r_k}}
=\beta^S_{r_k}+\Im\me{\chi_{r_k}}{G_k}{\chi_{r_k}}.
\label{eq:parentconnection}
\end{equation}

Likewise, the $m\times m$ matrices $R_{r_k}$ and $C_{r_k}$ governing measurement $k+1$ can be evaluated directly in the $d$-dimensional system space ($d=\dim\mathcal H_S$) using the $d\times d$ compensator $G_{k+1}$. Abbreviating $\tilde\chi=\tilde\chi_{r_k}$, $p=p_{r_k}$, $K_\alpha=K_\alpha^{(k+1)}$, $R=R_{r_k}$, and $C=C_{r_k}$,
\begin{equation}
\begin{aligned}
R_{\alpha\alpha'}
&=\frac{\me{\tilde\chi}{K_{\alpha'}^\dagger K_\alpha}{\tilde\chi}}{p},\\
C_{\alpha\alpha'}
&=\frac{\me{\tilde\chi}{K_{\alpha'}^\dagger(G_{k+1}K_\alpha+\partial_\lambda K_\alpha)}{\tilde\chi}}{p}
+\frac{\me{\tilde\chi}{K_{\alpha'}^\dagger K_\alpha}{\partial_\lambda\tilde\chi}}{p}
-\frac{\partial_\lambda p}{2p}R_{\alpha\alpha'}.
\end{aligned}
\label{eq:slices3}
\end{equation}
The terms involving $\partial_\lambda\tilde\chi$, $\partial_\lambda K_\alpha$, and $G_{k+1}$ account for the parameter dependence of the current state, interaction $k+1$, and steps $k+2,\ldots,N$, respectively. The final term is a real multiple of $R$ and drops out of $W=(C-C^\dagger)/(2i)$, while the $1/p$ normalization ensures $\Tr R=1$ and $\Tr W=\beta_{r_k}^{(N)}$. Because $\beta_{r_k}^{(N)}$ is a martingale with terminal value $\beta^S_{r_N}$ (Appendix~\ref{app:construction}), $\beta_{r_k}^{(N)}=\Ee[\beta^S_{r_N}\mid r_k]$ for any measurement strategy; in a zero-diagonal basis, every increment vanishes.

\noindent\begin{minipage}{\textwidth}
\begin{algorithm}[the adaptive readout]\label{alg:readout}
\ \\[-1.1em]
\begin{enumerate}\setlength\itemsep{1pt}
\item[] Prior to the experiment, compute $\{G_k\}$ backward from $G_N=0$ via Eq.~\eqref{eq:compensator}. At step $k$, maintain the pair $(\ket{\tilde\chi_{r_k}},\ket{\partial_\lambda\tilde\chi_{r_k}})$.
\item Evaluate $R_{r_k}$ and $W_{r_k}$ from Eq.~\eqref{eq:slices3} using the reference Kraus operators and $G_{k+1}$ (the term proportional to $\partial_\lambda p$ is a real multiple of $R_{r_k}$ and drops out of $W_{r_k}$).
\item Set $\beta_{r_k}^{(N)}=\Tr W_{r_k}$ and $X_{r_k}=W_{r_k}-\beta_{r_k}^{(N)}R_{r_k}$.
\item Construct the zero-diagonal basis $\{\ket{u_{j\mid r_k}}\}$ via Algorithm~\ref{alg} and measure $E_{k+1}$.
\item Given outcome $j$, set $r_{k+1}=(r_k,j)$, form $M=M_{j\mid r_k}$, and update
$\ket{\tilde\chi_{r_{k+1}}}=M\ket{\tilde\chi_{r_k}}$ and
$\ket{\partial_\lambda\tilde\chi_{r_{k+1}}}=M\ket{\partial_\lambda\tilde\chi_{r_k}}+(\partial_\lambda M)\ket{\tilde\chi_{r_k}}$.
Advance $k$.
\end{enumerate}
\end{algorithm}
\end{minipage}

For numerical stability, $\ket{\tilde\chi_{r_k}}$ and $\ket{\partial_\lambda\tilde\chi_{r_k}}$ can be rescaled together by any parameter-independent positive factor without changing Eq.~\eqref{eq:slices3}. Per bin, Algorithm~\ref{alg:readout} costs $O(md^2+m^2d+m^4)$ ($O(d^2)$ for two-level bins), where $d=\dim\mathcal H_S$ includes any non-Markovian memory absorbed into $S$.

\section{Stationary compensator and bounded loss}
\label{app:stationary}

In this appendix we derive the decomposition~\eqref{eq:Gdecomp} and the uniform loss bound~\eqref{eq:stationaryloss} for a time-homogeneous, finite-dimensional mixing channel $\mathcal E(\rho)=\sum_\alpha K_\alpha\rho K_\alpha^\dagger$, under the same assumptions as in the main text.

Differentiating the trace-preservation condition $\sum_\alpha K_\alpha^\dagger K_\alpha=\id$ shows that $Q=\sum_\alpha K_\alpha^\dagger\partial_\lambda K_\alpha$ is anti-Hermitian. Since $\rho_{\mathrm{ss}}$ is Hermitian, $c=\Tr(\rho_{\mathrm{ss}}Q)$ is purely imaginary and $Q-c\id$ is anti-Hermitian. The subspace $\mathcal S_0=\{Y:\Tr(\rho_{\mathrm{ss}}Y)=0\}$ is invariant under $\mathcal E^\dagger$, as $\Tr[\rho_{\mathrm{ss}}\mathcal E^\dagger(Y)]=\Tr[\mathcal E(\rho_{\mathrm{ss}})Y]=\Tr(\rho_{\mathrm{ss}}Y)$. Because $\mathcal E$ is mixing, the spectral radius $\mu_0$ of $\mathcal E^\dagger|_{\mathcal S_0}$ satisfies $\mu_0<1$, so $\id-\mathcal E^\dagger$ is invertible on $\mathcal S_0$. Equation~\eqref{eq:Ginfdef} therefore admits a unique solution in $\mathcal S_0$, given by the convergent Neumann series $G_\infty=\sum_{p=0}^\infty(\mathcal E^\dagger)^p(Q-c\id)=\sum_{p=0}^\infty[(\mathcal E^\dagger)^p(Q)-c\id]$, where we used $\mathcal E^\dagger(\id)=\id$. Taking the Hermitian conjugate of Eq.~\eqref{eq:Ginfdef} shows that $-G_\infty^\dagger$ satisfies the same equation, since $\mathcal E^\dagger(Y)^\dagger=\mathcal E^\dagger(Y^\dagger)$ and $Q-c\id$ is anti-Hermitian; uniqueness then implies $G_\infty^\dagger=-G_\infty$.

Substituting $Q=c\id+G_\infty-\mathcal E^\dagger(G_\infty)$ into $G_k=\sum_{p=0}^{N-k-1}(\mathcal E^\dagger)^p(Q)$ and using $\mathcal E^\dagger(\id)=\id$ yields a telescoping sum that reduces directly to Eq.~\eqref{eq:Gdecomp}. In Eq.~\eqref{eq:slices3}, shifting $G_{k+1}\to G_{k+1}+i\alpha\id$ with $\alpha\in\RR$ shifts $C_{r_k}\to C_{r_k}+i\alpha R_{r_k}$, $W_{r_k}\to W_{r_k}+\alpha R_{r_k}$, and $\beta_{r_k}^{(N)}=\Tr W_{r_k}\to\beta_{r_k}^{(N)}+\alpha$ (since $\Tr R_{r_k}=1$), leaving $X_{r_k}=W_{r_k}-\beta_{r_k}^{(N)}R_{r_k}$ invariant. Moreover, because $G_\infty\in\mathcal S_0$ and $\mathcal E^\dagger|_{\mathcal S_0}$ has spectral radius $\mu_0<1$, for any $\mu\in(\mu_0,1)$ there exists a constant $A>0$ such that $\|(\mathcal E^\dagger)^p(G_\infty)\|\le A\mu^p\|G_\infty\|$ for all $p\ge0$; the final term in Eq.~\eqref{eq:Gdecomp} thus decays exponentially with $N-k$.

To bound the readout loss of the stationary protocol, let $W^\infty_{r_k}$ denote the matrix $W_{r_k}$ obtained from Eq.~\eqref{eq:slices3} with $G_\infty$ in place of $G_{k+1}$, and define $X^\infty_{r_k}=W^\infty_{r_k}-(\Tr W^\infty_{r_k})R_{r_k}$. At step $k+1$, the stationary protocol measures $E_{k+1}$ in a zero-diagonal basis $\{\ket{u_{j\mid r_k}}\}$ of $X^\infty_{r_k}$. Using $\ket{\tilde\chi_{r_{k+1}}}=M_{j\mid r_k}\ket{\tilde\chi_{r_k}}$ with $r_{k+1}=(r_k,j)$, the diagonal elements of $W^\infty_{r_k}$ for outcomes with $p(j\mid r_k)>0$ are
\begin{equation}
\me{u_{j\mid r_k}}{W^\infty_{r_k}}{u_{j\mid r_k}}
=p(j\mid r_k)\big(\beta^S_{r_{k+1}}+\Im\me{\chi_{r_{k+1}}}{G_\infty}{\chi_{r_{k+1}}}\big),
\label{eq:Winfdiag}
\end{equation}
while substituting $\mathcal E^\dagger(G_\infty)+Q=G_\infty+c\id$ [Eq.~\eqref{eq:Ginfdef}] into the trace yields
\begin{equation}
\Tr W^\infty_{r_k}
=\beta^S_{r_k}+\Im\me{\chi_{r_k}}{\mathcal E^\dagger(G_\infty)+Q}{\chi_{r_k}}
=\beta^S_{r_k}+\Im\me{\chi_{r_k}}{G_\infty}{\chi_{r_k}}+\Im c.
\label{eq:Winftrace}
\end{equation}
Since $\me{u_{j\mid r_k}}{R_{r_k}}{u_{j\mid r_k}}=p(j\mid r_k)$, the condition $\me{u_{j\mid r_k}}{X^\infty_{r_k}}{u_{j\mid r_k}}=0$ gives $\beta^S_{r_{k+1}}+\Im\me{\chi_{r_{k+1}}}{G_\infty}{\chi_{r_{k+1}}}=\beta^S_{r_k}+\Im\me{\chi_{r_k}}{G_\infty}{\chi_{r_k}}+\Im c$ for every nonzero-probability outcome. Iterating from $k=0$ to $n-1$ yields
\begin{equation}
\beta^S_{r_n}+\Im\me{\chi_{r_n}}{G_\infty}{\chi_{r_n}}
=\beta^S_{r_0}+\Im\me{\chi_{r_0}}{G_\infty}{\chi_{r_0}}+n\Im c
\label{eq:conservedsum}
\end{equation}
for every nonzero-probability record $r_n$. For any fixed stopping step $n$ chosen independently of the measurement record, the right-hand side is constant across records, so $\Var_{r_n}(\beta^S_{r_n})=\Var_{r_n}(\Im\me{\chi_{r_n}}{G_\infty}{\chi_{r_n}})$.

Because $G_\infty$ is anti-Hermitian, $-iG_\infty$ is Hermitian and $\Im\me{\chi_{r_n}}{G_\infty}{\chi_{r_n}}=\me{\chi_{r_n}}{(-iG_\infty)}{\chi_{r_n}}$ lies in $[\lambda_{\min}(-iG_\infty),\lambda_{\max}(-iG_\infty)]$, an interval of width $\osc(G_\infty):=\lambda_{\max}(-iG_\infty)-\lambda_{\min}(-iG_\infty)$. Since the variance of any random variable confined to an interval of width $\osc(G_\infty)$ is at most $\osc(G_\infty)^2/4$, Eq.~\eqref{eq:stoppingbudget} yields
\begin{equation}
\begin{aligned}
0&\le\Fglob_n-\Fcl(n)-\Ee_{r_n}\big[F(\chi_{r_n})\big]=4\Var_{r_n}(\beta^S_{r_n})\\
&=4\Var_{r_n}\!\big(\Im\me{\chi_{r_n}}{G_\infty}{\chi_{r_n}}\big)\le\osc(G_\infty)^2.
\end{aligned}
\label{eq:stationarybound}
\end{equation}
This bound holds for any fixed $n$ without assuming convergence of the conditional state or of the readout loss as $n\to\infty$. For the driven-qubit model of Eq.~\eqref{eq:qubitmodel} at $\Delta=0.6\gamma$, $\gamma=\Omega=1$, and $\delta t=0.01$, we obtain $\osc(G_\infty)\approx 1.54\gamma^{-1}$ and thus $\osc(G_\infty)^2\approx 2.38\gamma^{-2}$. At $\gamma t_n=30$, where $\Fglob_n=40.48\gamma^{-2}$ and the asymptotic QFI rate is $f/\delta t\approx 1.33\gamma^{-1}$, the sampled stationary loss is $0.040\text{--}0.042\gamma^{-2}$ across independent random seeds (standard errors $0.001\text{--}0.002\gamma^{-2}$).

\section{Displaced-counting approximation to the readout}
\label{app:displacement}

We compare displaced photon counting with an ideal rotated basis on a single collision bin. Each bin carries at most one excitation, so its state lies in $\mathcal H_b=\mathrm{span}\{\ket0,\ket1\}$ (a truncation specific to the collision model rather than a finite-duration optical mode). To describe a displacement, we embed $\mathcal H_b$ in a bosonic mode with annihilation operator $b$ and write $P_b$ for the projector onto $\mathcal H_b$. On $\mathcal H_b$, we use $\sigma_z=\ket1\bra1-\ket0\bra0$ and $\sigma_x+i\sigma_y=2\ket1\bra0$.

Applying the displacement $D(\zeta)=e^{\zeta b^\dagger-\zeta^*b}$ before photon-number detection implements the positive-operator-valued measure (POVM) $E_n=D(\zeta)^\dagger\ket n\bra nD(\zeta)$ and can populate Fock states outside $\mathcal H_b$. From $\ip0{D(\zeta)^\dagger0}=e^{-|\zeta|^2/2}$ and $\ip1{D(\zeta)^\dagger0}=-\zeta e^{-|\zeta|^2/2}$, the no-count POVM element restricted to $\mathcal H_b$ is
\begin{equation}
P_bE_0P_b=e^{-|\zeta|^2}\big(1+|\zeta|^2\big)\ket v\bra v,\qquad
\ket v=\frac{\ket0-\zeta\ket1}{\sqrt{1+|\zeta|^2}}.
\label{eq:povm}
\end{equation}
Let $\theta$ (measured from $+z$) and $\vartheta$ be the polar and azimuthal angles of the target measurement axis $+\hat n$. Placing the Bloch vector of $\ket v$ along $-\hat n$ fixes
\begin{equation}
|\zeta|=\tan\tfrac\theta2,\qquad \arg\zeta=-\vartheta.
\label{eq:dictionary}
\end{equation}
At $\zeta=0$ this reduces to photon counting. The prefactor in Eq.~\eqref{eq:povm} equals $1-\tfrac12|\zeta|^4+O(|\zeta|^6)$. Under binary click/no-click detection, the click POVM element $P_b-P_bE_0P_b$ therefore contains a component $\tfrac12|\zeta|^4\ket v\bra v$ along the no-count state. This element has rank two, so a click generally leaves the conditional state mixed, outside the pure-state decomposition of Eq.~\eqref{eq:budget}.

Photon-number-resolving detection keeps every POVM element rank one and every conditional state pure. Recording the outcomes $n=0,1,\ldots$ in orthogonal states of an auxiliary register (a Naimark dilation) places this readout within the framework of Appendix~\ref{app:budget}, with $\zeta$ chosen at $\lambda_0$ and held fixed under $\partial_\lambda$. Since $\Tr(P_bE_0P_b)+\Tr(P_bE_1P_b)=2-2|\zeta|^2+O(|\zeta|^4)$, the remaining weight lies in nonorthogonal rank-one outcomes with $n\ge2$. Numerically, we keep $n=0,1,2,3$ and complete the POVM with the eigendecomposition of the residual positive operator. For $\Delta=0.6\gamma$, $\gamma=\Omega=1$, $T=5/\gamma$, $\delta t=0.01$, and $2\times10^4$ records, four times the record-averaged sum of Eq.~\eqref{eq:nodeleak} over all steps gives a readout loss of $(1.257\pm0.012)\times10^{-3}\gamma^{-2}$ (one standard error). Raising the cutoff from $n=3$ to $n=6$ over $4000$ matched records changes the loss by less than $2\times10^{-14}\gamma^{-2}$.

\section{Numerical method and parameters}
\label{app:numerics}

In the collision model of Eq.~\eqref{eq:qubitmodel}, valid for $0\le\gamma\delta t\le1$, we estimate $\lambda=\Omega$ at fixed $\Delta$ and $\gamma$. We compute $\partial_\lambda e^{-iH\delta t}$ exactly, without finite differences, from the upper-right block of $\exp\begin{psmallmatrix}-iH\delta t&-i(\partial_\lambda H)\delta t\\0&-iH\delta t\end{psmallmatrix}$~\cite{almohy_frechet_2009}. At $\Delta=0$, fixed phase redefinitions of $\ket e$ and of the one-photon state make $K_0$, $K_1$, and their $\Omega$-derivatives real. For $\Delta\ne0$, the term $-i\Delta\ket e\bra e\,\delta t$ cannot be removed by such redefinitions.

To compute the exact benchmark $\Fglob_k$ without constructing the full joint state, we propagate the $2\times2$ sensor matrices $\rho_k=\Tr_E\ket{\Psi^{(k)}}\bra{\Psi^{(k)}}$, $\varsigma_k=\Tr_E\ket{\partial_\lambda\Psi^{(k)}}\bra{\Psi^{(k)}}$, and $\tau_k=\Tr_E\ket{\partial_\lambda\Psi^{(k)}}\bra{\partial_\lambda\Psi^{(k)}}$ via
\begin{align}
\rho_{k+1}&=\textstyle\sum_\alpha K_\alpha\rho_kK_\alpha^\dagger,\notag\\
\varsigma_{k+1}&=\textstyle\sum_\alpha\big((\partial_\lambda K_\alpha)\rho_kK_\alpha^\dagger+K_\alpha\varsigma_kK_\alpha^\dagger\big),\label{eq:twosided}\\
\tau_{k+1}&=\textstyle\sum_\alpha\big((\partial_\lambda K_\alpha)\rho_k(\partial_\lambda K_\alpha)^\dagger
+(\partial_\lambda K_\alpha)\varsigma_k^\dagger K_\alpha^\dagger
+K_\alpha\varsigma_k(\partial_\lambda K_\alpha)^\dagger+K_\alpha\tau_kK_\alpha^\dagger\big),\notag
\end{align}
initialized at $\rho_0=\ket g\bra g$ and $\varsigma_0=\tau_0=0$, giving $\Fglob_k=4(\Tr\tau_k-|\Tr\varsigma_k|^2)$ independently of the readout.

Along each of $N_{\mathrm{traj}}$ sampled records, we propagate $\ket{\tilde\chi_{r_k}}$ and $\ket{\partial_\lambda\tilde\chi_{r_k}}$ (rescaled jointly for stability) and evaluate the record score and sensor connection from $\partial_\lambda\ln p_{r_k}+2i\beta^S_{r_k}=2\ip{\tilde\chi_{r_k}}{\partial_\lambda\tilde\chi_{r_k}}/p_{r_k}$, together with $F(\chi_{r_k})=4(\|\partial_\lambda\tilde\chi_{r_k}\|^2/p_{r_k}-|\ip{\tilde\chi_{r_k}}{\partial_\lambda\tilde\chi_{r_k}}|^2/p_{r_k}^2)$ and Eq.~\eqref{eq:parentconnection}. Sample averages over $N_{\mathrm{traj}}$ records estimate $\Fcl(k)$, $\Ee_{r_k}[F(\chi_{r_k})]$, and $4\Var_{r_k}(\beta^S_{r_k})$. For Fig.~\ref{fig:qfi}(a) and Table~\ref{tab:results}, we average $(\partial_\lambda\ln p_{r_N})^2+F(\chi_{r_N})$ directly and compute its standard error from the sample standard deviation of the sum divided by $\sqrt{N_{\mathrm{traj}}}$ to retain covariance between the two terms.

\begin{figure}[tbp]
\centering
\includegraphics[width=0.55\textwidth]{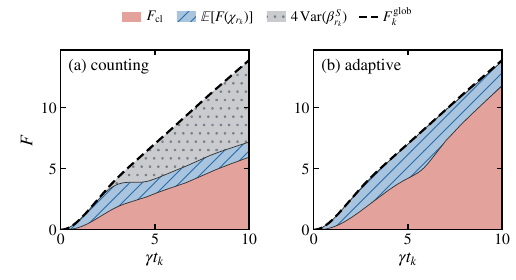}
\caption{Information budget for experiments ending at $t_k=k\delta t$ under (a)~photon counting and (b)~adaptive readout optimized for $\gamma T=10$ ($\Delta=0.6\gamma$, $\gamma=\Omega=1$, $\delta t=0.01$, $N_{\mathrm{traj}}=6\times10^4$, units of $\gamma^{-2}$). Shaded regions show the record CFI (red), mean conditional sensor QFI (blue hatched), and readout loss at $t_k$ (gray dotted), compared against the independently calculated $\Fglob_k$ (black dashed). In (b), the adaptive loss peaks at $0.8\%$ of $\Fglob_k$ near $\gamma t=2$ and vanishes at the target time.}
\label{fig:budgettime}
\end{figure}

\begin{table}[tbp]
\centering
\begin{ruledtabular}
\begin{tabular}{cccccc}
$\Delta/\gamma$ & $\Fglob_N$ & counting (\%) & adaptive (\%)
& counting loss & ideal adaptive loss\\
\hline
$0.0$ & $12.59$ & $99.9\pm0.9$ & $99.9\pm0.9$ & $0$ & $0$\\
$0.3$ & $10.77$ & $72.7\pm0.3$ & $98.8\pm0.9$ & $2.881\pm0.028$ & $0$\\
$0.6$ & $7.04$ & $59.1\pm0.3$ & $99.3\pm0.8$ & $2.858\pm0.011$ & $0$\\
$1.0$ & $3.49$ & $68.7\pm0.5$ & $100.0\pm1.0$ & $1.099\pm0.006$ & $0$\\
\end{tabular}
\end{ruledtabular}
\caption{Directly sampled fraction of global QFI recovered, $[\Fcl(N)+\Ee_{r_N}[F(\chi_{r_N})]]/\Fglob_N$ (in percent), for Fig.~\ref{fig:qfi}(a). Sampled adaptive fractions fluctuate around the exact value $100\%$. Counting losses are sampled except for the exact resonance value, while ideal adaptive losses vanish by Eq.~\eqref{eq:saturation}. Uncertainties are one standard error including the covariance between record and conditional contributions. QFI and loss are in units of $\gamma^{-2}$.}
\label{tab:results}
\end{table}

At $\delta t=0.01$, $\Delta=0.6\gamma$, and $T=5/\gamma$, the collision model agrees with Richardson extrapolation to the continuous-time Lindblad limit within $0.18\%$ for $\Fglob_N$. To test robustness to an error in the reference value $\lambda_0$, we compute the bases with $\Omega$ overestimated by $1\%$, $2\%$, and $5\%$ at $\Delta=0.4\gamma$ and $T=5/\gamma$ ($2\times10^4$ records per offset). The resulting losses of the ancilla readout, four times the terminal sample variance of $\beta^S_{r_N}$ evaluated at the true $\Omega$, are $3.8\times10^{-4}$, $1.4\times10^{-3}$, and $6.7\times10^{-3}$ in units of $\gamma^{-2}$.
\end{document}